\PassOptionsToPackage{svgnames,table}{xcolor}
\PassOptionsToClass{natbib=false}{acmart}
\documentclass[acmsmall,screen,nonacm]{acmart}
\usepackage[backend=biber,datamodel=acmdatamodel,style=acmnumeric,sorting=none]{biblatex}
\usepackage{adjustbox}
\usepackage{amsmath} %
\usepackage{amsthm}
\usepackage{caption}
\usepackage{contour}
\usepackage{csquotes} %
\usepackage[inline]{enumitem} %
\usepackage[T1]{fontenc}
\usepackage{graphicx} %
\usepackage{hyperref} %
\usepackage{listings}
\usepackage{pdfrender}
\usepackage{pifont}
\usepackage{tcolorbox}
\usepackage{stmaryrd}
\DeclareFontFamily{U}{stmry}{}
\DeclareFontShape{U}{stmry}{m}{n}{
  <-5.5>stmary5 <5.5-6.5>stmary6 <6.5-7.5>stmary7
  <7.5-8.5>stmary8 <8.5-9.5>stmary9 <9.5->stmary10
}{}
\usepackage{wrapfig}
\usepackage{xcolor}
\usepackage{xspace}
\tcbuselibrary{skins,breakable,listings}
\newcommand{\litmustest}[2]{%
  \begingroup
  \small
  \begin{adjustbox}{center}
    \begin{tabular}{|c|}
      \hline
      $#1$ \\
      \hline
      \raisebox{0pt}[\dimexpr\height+2pt\relax][\dimexpr\depth+2pt\relax]{$#2$} \\
      \hline
    \end{tabular}
  \end{adjustbox}%
  \endgroup
}
\newenvironment{litmusfigure}[1][tbp]{%
  \begin{figure}[#1]\centering\small
}{\end{figure}}
\newenvironment{compactlitmus}{%
  \par\addvspace{\smallskipamount}\noindent\ignorespaces
}{%
  \par\addvspace{\smallskipamount}\ignorespacesafterend
}
\usepackage{subcaption} %
\usepackage{refinement}%
\usepackage{mathpartir} %
\usepackage{tikz} %
\usepackage{cleveref} %
\usetikzlibrary{arrows.meta,backgrounds,calc,tikzmark}

\renewcommand{\eg}{\text{e.g.}\xspace}

\newcommand{\resp}{\text{resp.}\xspace}

\Crefname{figure}{\text{Fig.}}{\text{Figs.}}
\crefname{figure}{\text{Fig.}}{\text{Figs.}}
\crefname{section}{\S{}}{Section}
\crefformat{section}{#2\S{}#1#3}
\Crefformat{section}{Section #2#1#3}
\crefformat{appendix}{#2\S{}#1#3}
\Crefname{appendix}{Appendix}{Appendix}
\Crefformat{appendix}{Appendix #2#1#3}
\crefname{definition}{\text{Def.\xspace}}{\text{Definitions}}
\Crefname{definition}{\text{Definition}}{\text{Definitions}}

\newcounter{mylabelcounter}
\makeatletter
\newcommand{\labelAxiom}[2]{%
\hfill{\textsc{(#1)}}\refstepcounter{mylabelcounter}
\immediate\write\@auxout{%
  \string\newlabel{#2}{{\unexpanded{\textsc{#1}}}{\thepage}{{\unexpanded{\textsc{#1}}}}{mylabelcounter.\number\value{mylabelcounter}}{}}
}%
}
\makeatother
\definecolor{highlightcolor}{HTML}{F0E0F0}
\definecolor{highlightcoloralt}{HTML}{FFFFE3}

\newlength{\Oldarrayrulewidth}

\newcolumntype{?}{!{\vrule width 1pt}}

\usepackage{pifont}
\newcommand{\newxspacedcommand}[2]{\newcommand{#1}{\xspace{#2}\xspace}}

\newcommand{\doneE}{\ensuremath{\mathtt{ack_p}}\xspace}
\newcommand\doneEL\doneE
\newcommand\doneER\doneE

\newcommand{\code}[1]{\ensuremath{\mathtt{#1}}\xspace}

\newcommand{\cskip}{\code{skip}}

\newcommand{\Progs}{\ensuremath{\mathsf{Prog}}\xspace}

\newcommand{\prog}{\ensuremath{\mathsf{P}}\xspace}

\newcommand{\Vals}{{\sf Val}}

\newcommand{\node}{n\xspace}

\newxspacedcommand{\POdef}{\sc POdef}
\newxspacedcommand{\HBdef}{\sc HBdef}
\newxspacedcommand{\MOdef}{\sc MOdef}
\newxspacedcommand{\SCdef}{\sc SCdef}
\newxspacedcommand{\SWdef}{\sc SWdef}
\newxspacedcommand{\Acyclicity}{\sc Acyclicity}

\definecolor{darkgrey}{rgb}{0.4,0.4,0.4}
\definecolor{darkturquoise}{rgb}{0.012, 0.502, 0.486}
\definecolor{rocolor}{HTML}{4B0082}
\definecolor{raocolor}{HTML}{006600}
\definecolor{arcolor}{HTML}{FB607F}
\colorlet{colorPO}{darkgray!80!black}
\colorlet{colorPPO}{magenta}
\colorlet{colorOPPO}{magenta}
\colorlet{colorIPPO}{cyan}
\colorlet{colorRF}{green!60!black}
\colorlet{colorMO}{orange}
\colorlet{colorRO}{rocolor}
\colorlet{colorFR}{purple}
\colorlet{colorHB}{blue}
\colorlet{colorPF}{brown!80!black}
\colorlet{colorRAO}{raocolor}
\colorlet{colorAR}{arcolor}
\colorlet{colorOB}{teal}
\colorlet{colorIB}{blue}

\tikzset{
   every path/.style={>=stealth},
   po/.style={->,color=colorPO,thin,shorten >=-0.5mm,shorten <=-0.5mm},
   rf/.style={->,color=colorRF,dashed,shorten >=-0.5mm,shorten <=-0.5mm},
   mo/.style={->,color=colorMO,dotted,very thick,shorten >=-0.5mm,shorten <=-0.5mm},
   fr/.style={->,color=colorFR,dotted,thick,shorten >=-0.5mm,shorten <=-0.5mm},
}
\newxspacedcommand{\Read}{\mathcal{R}}
\newxspacedcommand{\Write}{\mathcal{W}}

\newxspacedcommand{\modelRDMA}{{RDMA}\xspace}
\newxspacedcommand{\modelTSO}{{TSO}\xspace}
\newxspacedcommand{\modelPSO}{{PSO}\xspace}
\newxspacedcommand{\modelSC}{{SC}\xspace}
\newxspacedcommand{\modelRDT}{RDT}
\newxspacedcommand{\modelSCw}{\emph{The quite nice and fairly SC execution}}
\newxspacedcommand{\disipClServ}{{\it \textbf{client-server discipline}}}
\newxspacedcommand{\TSOva}{\sc TSOva}
\newxspacedcommand{\SWva}{\sc SWva}
\newxspacedcommand{\MOva}{\sc MOva}
\newxspacedcommand{\compNodes}{\Node}
\newxspacedcommand{\compCPU}{CPU}
\newxspacedcommand{\compNIC}{NIC}
\newxspacedcommand{\compProcs}{Proc}
\newxspacedcommand{\compRegisters}{Register}
\newxspacedcommand{\compOpId}{Id}
\newxspacedcommand{\compMemLoc}{Loc}
\newxspacedcommand{\compVal}{Val}
\newxspacedcommand{\compOp}{Op}
\newxspacedcommand{\compQP}{queue pair}
\newxspacedcommand{\compActions}{Action}
\newxspacedcommand{\emptylist}{[\thinspace]}
\newxspacedcommand{\nicOutQueue}{nic\_out\_que}
\newxspacedcommand{\nicInQueue}{nic\_in\_que}
\newxspacedcommand{\nicCompleted}{rem\_nic\_acks}
\newxspacedcommand{\lastRDMAop}{last\_rdma\_op}
\newxspacedcommand{\nicLastAcked}{cq\_last}
\newxspacedcommand{\nicCQ}{cq}
\newxspacedcommand{\nicBuffer}{nic\_buffer}
\newxspacedcommand{\nicBufferLoc}{nic\_buff\_loc}
\newxspacedcommand{\nicBufferRem}{nic\_buff\_rem}
\newxspacedcommand{\buffer}{buffer}
\newxspacedcommand{\procNode}{node}
\newxspacedcommand{\typeStatus}{Status}
\newxspacedcommand{\valueCompleted}{``compl"}
\newxspacedcommand{\valuePending}{``pend"}
\newxspacedcommand{\valueACK}{ACK}
\newxspacedcommand{\execProcess}{exec}
\newxspacedcommand{\bufferFlush}{bufferFlush}
\newxspacedcommand{\nicBufferFlush}{nicBufferFlush}
\newxspacedcommand{\execNICsecondStep}{execLocalPreps}
\newxspacedcommand{\execNICthirdStep}{execRemRecieve}
\newxspacedcommand{\execNICfourthStep}{execRemRespond}
\newxspacedcommand{\execNICfifthStep}{handleResponse}
\newxspacedcommand{\execNICsingleStep}{{nicExec}\xspace}
\newxspacedcommand{\hlprIsRemRead}{isRemoteRead}
\newxspacedcommand{\hlprIsRemWrite}{isRemoteWrite}
\newxspacedcommand{\hlprMakeRemWrite}{makeRemoteWrite}
\newxspacedcommand{\hlprIsAtomic}{isAtomic}
\newxspacedcommand{\hlprPerformAtomic}{performAtomic}
\newxspacedcommand{\hlprIsCompletion}{isCompletions}
\newxspacedcommand{\hlprMakecompletion}{makeCompletion}
\newxspacedcommand{\hlprGetQueuePair}{getQueuePair}

\newcommand{\tso}{\stso}

\newcommand\updmem\lhd

\newxspacedcommand{\ParTSO}{ParTSO}
\newcommand{\defeq}{\triangleq}

\newcommand{\trp}{\Rightarrow}

\newcommand\partso{\tso}
\newcommand\ntso\partso

\newcommand{\inarr}[1]{\begin{array}{@{}l@{}}#1\end{array}}

\newcommand{\inarrIIs}[2]{\begin{array}{@{~}l@{~~}|@{~~}l@{~}}\inarr{#1}&\inarr{#2}\end{array}}
\newcommand{\inarrIII}[3]{\begin{array}{@{}l@{~~}|@{~~}l@{~~}|@{~~}l@{}}\inarr{#1}&\inarr{#2}&\inarr{#3}\end{array}}

\newcommand{\stso}{\ensuremath{\mathsf{b}}\xspace}

\newcommand{\arrcomm}[1]{\ensuremath{\xrightarrow{#1}}}
\newcommand{\arrprog}[2][\thread]{\ensuremath{\xrightarrow{#1:#2}}}

\newcommand{\empL}{\ensuremath{\varepsilon}}

\newcommand{\seq}[1]{\ensuremath{\langle#1\rangle}}
\newcommand{\close}[1]{\ensuremath{#1^*}}

\newcommand{\set}[1]{\left\{{#1}\right\}}
\newcommand{\mset}[1]{\set{#1}_{\mathcal{M}}}
\newcommand{\emptymset}{\emptyset_{\mathcal{M}}}

\newcommand{\st}{\; | \;}
\newcommand{\sizeof}[1]{|#1|}
\newcommand{\idx}{\ensuremath{\mathsf{idx}}}

\newcommand{\applyReduce}{\mathsf{zipReduce}}
\newcommand{\slice}{\mathsf{slice}}

\newcommand{\concat}{\mathsf{concat}}
\newcommand{\toSet}{\mathsf{set}}

\newcommand{\parahead}[1]{\textbf{#1}\;\;}
\newcommand{\smallsection}[1]{\smallskip\parahead}

\newcommand{\guidepathsep}{%
  \kern.45em\raisebox{.13ex}{\tikz[x=1ex,y=1ex,baseline]{%
    \draw[line width=.21ex,line cap=round,line join=round] (0,0)--(.64,.60)--(0,1.20);%
  }}\kern.45em}
\newtcolorbox{ncclquote}[1]{
  enhanced,breakable,sharp corners,frame hidden,colback=white,
  borderline west={1.35pt}{0pt}{black!65},
  boxsep=0pt,left=6pt,right=0pt,top=4pt,bottom=4pt,
  before skip=4pt,after skip=4pt,fontupper=\small\sffamily,
  before upper={{\footnotesize\bfseries #1\par}\nobreak\addvspace{\smallskipamount}}
}
\newtcblisting{guidelisting}{
  listing only,listing engine=listings,sharp corners,boxrule=0pt,
  colback=black!5,colframe=black!5,boxsep=0pt,
  left=4pt,right=4pt,top=2pt,bottom=2pt,before skip=3pt,after skip=3pt,
  listing options={basicstyle=\small\ttfamily,columns=fullflexible,
    keepspaces=true,showstringspaces=false,aboveskip=0pt,belowskip=0pt}
}
\newcounter{proposal}
\theoremstyle{acmdefinition}
\newtheorem{proposalblock}[proposal]{Proposal}
\theoremstyle{acmplain}
\crefname{proposal}{proposal}{proposals}
\Crefname{proposal}{Proposal}{Proposals}
\newcommand{\proposal}[1]{%
  \begin{proposalblock}\itshape
    #1%
  \end{proposalblock}%
}
\newcommand{\nvidia}{NVIDIA\xspace}
\newcommand{\nccl}{NCCL\xspace}
\newcommand{\cuda}{CUDA\xspace}
\newcommand{\mpi}{MPI\xspace}

\newcommand{\simpleSub}{\ensuremath{w}}
\newcommand{\simple}[1]{\ensuremath{#1_\simpleSub}}
\newcommand{\Bool}{\ensuremath{\mathcal{B}}}

\newcommand{\dmark}{%
  \contourlength{0.7pt}%
  \textcolor{blue!80!black}{%
  \rlap{\kern0.3em\ding{51}}%
  \contour{white}{\ding{51}}%
  \kern0.3em%
  }%
}
\newcommand{\cmark}{\textcolor{green!60!black}{\ding{51}}\xspace}
\newcommand{\xmark}{\textcolor{red!80!black}{\ding{55}}\xspace}
\newcommand{\demand}{\dmark}
\newcommand{\accept}{\cmark}
\newcommand{\reject}{\xmark}
\newcommand{\dontcare}{\_}
\newcommand{\gid}[1]{\hat{#1}}

\newcommand{\cmd}{\ensuremath{\mathsf{C}}}
\newcommand{\cmds}{\ensuremath{\mathsf{Cs}}}
\newcommand{\Cmds}{\ensuremath{\mathsf{Cmd}}}
\newcommand{\stream}{\ensuremath{\sigma}}

\newcommand{\nStreamIndices}{\ensuremath{L}}
\newcommand{\streams}{\ensuremath{\mathsf{S}}}
\newcommand{\Streams}{\ensuremath{\mathsf{Stream}}}
\newcommand{\streamId}{\ensuremath{\mathsf{s}}}
\newcommand{\streamIds}{\ensuremath{\mathsf{ss}}}
\newcommand{\StreamIds}{\ensuremath{\mathsf{StreamId}}}
\newcommand{\mem}{\ensuremath{\mathsf{M}}}
\newcommand{\Mems}{\ensuremath{\mathsf{Memory}}}
\renewcommand{\comm}{\ensuremath{\gamma}}
\newcommand{\comms}{\ensuremath{\mathsf{Q}}}
\newcommand{\Comms}{\ensuremath{\mathsf{Comm}}}
\newcommand{\nComms}{\ensuremath{P}}
\newcommand{\commId}{\ensuremath{\mathsf{q}}}
\newcommand{\commIds}{\ensuremath{\mathsf{qs}}}
\newcommand{\CommIds}{\ensuremath{\mathsf{CommId}}}
\newcommand{\eventId}{\ensuremath{\mathsf{e}}}
\newcommand{\eventIds}{\ensuremath{\mathsf{es}}}
\newcommand{\EventIds}{\ensuremath{\mathsf{EventIds}}}

\newcommand{\channel}{\ensuremath{\chi}}
\newcommand{\channels}{\ensuremath{\mathsf{Ch}}}
\newcommand{\Channels}{\ensuremath{\mathsf{Chan}}}
\newcommand{\channelId}{\ensuremath{\mathsf{ch}}}

\newcommand{\ChannelIds}{\ensuremath{\mathsf{ChanId}}}

\newcommand{\Labs}{\ensuremath{\mathsf{Lab}}}
\newcommand{\lb}{\ensuremath{\text{l}}}
\newcommand{\syncLb}{\ensuremath{\mathsf{\lb_{\sync}}}}
\newcommand{\SyncLabs}{\ensuremath{\mathsf{SLab}}}
\newcommand{\BarrierLabs}{\ensuremath{\mathsf{BLab}}}
\newcommand{\barrierLb}{\ensuremath{\mathsf{\lb_{\barrier}}}}

\newcommand{\pcmd}{\ensuremath{\mathsf{pc}}}
\newcommand{\pcmds}{\ensuremath{\mathsf{pcs}}}
\newcommand{\PCmds}{\ensuremath{\mathsf{PCmd}}}

\newcommand{\POps}{\ensuremath{\mathsf{POp}}}
\newcommand{\pop}{\ensuremath{\mathsf{op_p}}}
\newcommand{\ccmd}{\ensuremath{\mathsf{cc}}}
\newcommand{\ccmds}{\ensuremath{\mathsf{ccs}}}
\newcommand{\CCmds}{\ensuremath{\mathsf{CCmd}}}
\newcommand{\COps}{\ensuremath{\mathsf{COp}}}
\newcommand{\cop}{\ensuremath{\mathsf{op_c}}}
\renewcommand{\op}{\ensuremath{\mathsf{op}}}
\newcommand{\ops}{\ensuremath{\mathsf{ops}}}
\newcommand{\Ops}{\ensuremath{\mathsf{Op}}}

\newcommand{\bcmd}{\ensuremath{\mathsf{bc}}}
\newcommand{\bcmds}{\ensuremath{\mathsf{bcs}}}
\newcommand{\BCmds}{\ensuremath{\mathsf{BCmd}}}

\newcommand{\group}[1]{\ensuremath{\mathsf{group\{{#1}\}}}}
\newcommand{\groupCmd}{\ensuremath{\mathsf{group}}}
\newcommand{\thread}{\ensuremath{\mathsf{t}}}
\newcommand{\threads}{\ensuremath{\mathsf{ts}}}
\newcommand{\Threads}{\ensuremath{\mathsf{Thread}}}
\newcommand{\nThreads}{\ensuremath{T}}
\newcommand{\rank}{\ensuremath{\mathsf{r}}}
\newcommand{\ranks}{\ensuremath{\mathsf{R}}}
\newcommand{\Ranks}{\ensuremath{\mathsf{Rank}}}
\newcommand{\nRanks}{\ensuremath{M}}
\newcommand{\buff}{\ensuremath{\beta}}
\newcommand{\buffs}{\ensuremath{\textit{B}}}

\newcommand{\nBuffIndices}{\ensuremath{K}}
\newcommand{\Buffs}{\ensuremath{\mathsf{Buffer}}}
\newcommand{\buffId}{\ensuremath{\mathsf{b}}}
\newcommand{\buffIds}{\ensuremath{\mathsf{B}}}
\newcommand{\BuffIds}{\ensuremath{\mathsf{BuffId}}}
\newcommand{\xbuff}{\ensuremath{\mathsf{x}}}
\newcommand{\ybuff}{\ensuremath{\mathsf{y}}}
\newcommand{\zbuff}{\ensuremath{\mathsf{z}}}
\newcommand{\ubuff}{\ensuremath{\mathsf{u}}}
\newcommand{\vbuff}{\ensuremath{\mathsf{v}}}
\newcommand{\wbuff}{\ensuremath{\mathsf{w}}}
\newcommand{\reduceOp}{\ensuremath{\mathsf{f}}}
\newcommand{\ncclCmdName}[1]{\ensuremath{\mathsf{#1}}}
\newcommand{\ncclRanks}[1]{\langle #1 \rangle}
\newcommand{\ncclBuffs}[1]{[ #1 ]}
\newcommand{\ncclContext}[1]{( #1 )}
\newcommand{\ncclBase}[4]{\ncclCmdName{#1}\ncclRanks{#2}\ncclBuffs{#3}\ncclContext{#4}}

\newcommand{\ncclPtoP}[6]{\ncclBase{#1}{#2, #3}{#4}{#5, #6}}
\newcommand{\ncclSymColl}[6]{\ncclBase{#1}{#2}{#3, #4}{#5, #6}}
\newcommand{\ncclSymCollF}[7]{\ncclBase{#1}{#2}{#3, #4}{#5, #6, #7}}
\newcommand{\ncclAsymRoot}[7]{\ncclBase{#1^{#2}}{#3}{#4, #5}{#6, #7}}
\newcommand{\ncclAsymRootF}[8]{\ncclBase{#1^{#2}}{#3}{#4, #5}{#6, #7, #8}}
\newcommand{\ncclAsymPeer}[7]{\ncclBase{#1^{#2}}{#3, #4}{#5}{#6, #7}}
\newcommand{\ncclAsymPeerF}[8]{\ncclBase{#1^{#2}}{#3, #4}{#5}{#6, #7, #8}}
\newcommand{\ncclSend}{\ncclPtoP{send}}
\newcommand{\ncclRecv}{\ncclPtoP{recv}}
\newcommand{\ncclCollOp}[4]{\ncclCmdName{#1}\ncclBuffs{#2,#3}\ncclContext{#4}}
\newcommand{\ncclCollOpF}[5]{\ncclCmdName{#1}\ncclBuffs{#2,#3}\ncclContext{#4,#5}}
\newcommand{\ncclSendRecvOp}[5]{\ncclBase{SendRecv}{#1, #2}{#3, #4}{#5}}
\newcommand{\ncclBroadcastRoot}{\ncclAsymRoot{broadcast}{root}}
\newcommand{\ncclBroadcastPeer}{\ncclAsymPeer{broadcast}{peer}}
\newcommand{\ncclScatterRoot}{\ncclAsymRoot{scatter}{root}}
\newcommand{\ncclScatterPeer}{\ncclAsymPeer{scatter}{peer}}
\newcommand{\ncclGatherRoot}{\ncclAsymRoot{gather}{root}}
\newcommand{\ncclGatherPeer}{\ncclAsymPeer{gather}{peer}}
\newcommand{\ncclReduceRoot}{\ncclAsymRootF{reduce}{root}}
\newcommand{\ncclReducePeer}{\ncclAsymPeerF{reduce}{peer}}
\newcommand{\ncclAllGather}{\ncclSymColl{allGather}}
\newcommand{\ncclAllToAll}{\ncclSymColl{allToAll}}
\newcommand{\ncclAllReduce}{\ncclSymCollF{allReduce}}
\newcommand{\ncclReduceScatter}{\ncclSymCollF{reduceScatter}}
\newcommand{\ncclBroadcastOp}{\ncclCollOp{Broadcast}}
\newcommand{\ncclScatterOp}{\ncclCollOp{Scatter}}
\newcommand{\ncclGatherOp}{\ncclCollOp{Gather}}
\newcommand{\ncclReduceOp}{\ncclCollOpF{Reduce}}
\newcommand{\ncclAllGatherOp}{\ncclCollOp{AllGather}}
\newcommand{\ncclAllToAllOp}{\ncclCollOp{AllToAll}}
\newcommand{\ncclAllReduceOp}{\ncclCollOpF{AllReduce}}
\newcommand{\ncclReduceScatterOp}{\ncclCollOpF{ReduceScatter}}
\newcommand{\getType}[1]{\ensuremath{\mathsf{name(#1)}}}
\newcommand{\getRank}[1]{\ensuremath{\mathsf{rank(#1)}}}
\newcommand{\getComm}[1]{\ensuremath{\mathsf{comm(#1)}}}
\newcommand{\getStream}[1]{\ensuremath{\mathsf{stream(#1)}}}

\newcommand{\getRankSrc}[1]{\ensuremath{\mathsf{rank_{src}(#1)}}}
\newcommand{\getRankDst}[1]{\ensuremath{\mathsf{rank_{dst}(#1)}}}
\newcommand{\getBuff}[1]{\ensuremath{\mathsf{buff(#1)}}}
\newcommand{\getBuffSrc}[1]{\ensuremath{\mathsf{buff_{src}(#1)}}}
\newcommand{\getBuffDst}[1]{\ensuremath{\mathsf{buff_{dst}(#1)}}}
\newcommand{\getBuffsSrc}[1]{\ensuremath{\mathsf{buffs_{src}(#1)}}}
\newcommand{\getBuffsDst}[1]{\ensuremath{\mathsf{buffs_{dst}(#1)}}}

\newcommand{\getOp}[1]{\ensuremath{\mathsf{func(#1)}}}
\newcommand{\getChannel}[1]{\ensuremath{\mathsf{channel(#1)}}}
\newcommand{\getChannelSimple}[1]{\ensuremath{\simple{\mathsf{channel}}(#1)}}

\newcommand{\enqueueGroup}{\ensuremath{\mathsf{enqueueGroup}}}
\newcommand{\enqueueGroupSimple}{\ensuremath{\simple{\mathsf{{enqueueGroup}}}}}
\newcommand{\groupToStream}{\ensuremath{\mathsf{groupToStream}}}
\newcommand{\groupToChannel}{\ensuremath{\mathsf{groupToChannel}}}

\newcommand{\mkSendRecv}{\ensuremath{\mathsf{mkSendRecv}}}
\newcommand{\mkCollective}{\ensuremath{\mathsf{mkCollective}}}
\newcommand{\commit}{\ensuremath{\mathsf{commit}}}
\newcommand{\disjointLocation}{\ensuremath{\mathsf{disjointLocation}}}
\newcommand{\evalOp}{\ensuremath{\mathsf{evalOp}}}

\newcommand{\barrier}{\ensuremath{\mathsf{barrier}}}
\newcommand{\sync}{\ensuremath{\mathsf{sync}}}
\newcommand{\event}{\ensuremath{\mathsf{event}}}
\newcommand{\wait}{\ensuremath{\mathsf{wait}}}

\newcommand{\doneSync}{\ensuremath{\mathsf{done}}}
\newcommand{\upmap}[3]{#1[#2 \mapsto #3]}
\newcommand{\subs}[1]{\ensuremath{\mathsf{sub(#1)}}}
\newcommand{\elemsubs}[1]{\ensuremath{\mathsf{elem(#1)}}}
\newcounter{infrule}
\crefname{infrule}{rule}{rules}
\Crefname{infrule}{Rule}{Rules}
\makeatletter
\NewDocumentCommand{\namedinferrule}{ m m m O{rule:#3} }{%
  \inferrule*[right={\textbf{(#3)}},width=0.85\linewidth]{#1}{#2}%
  \def\theinfrule{(#3)}%
  \refstepcounter{infrule}%
  \label{#4}%
}
\makeatother
\colorlet{src}{red}
\colorlet{dst}{blue}
\newcommand{\hlc}[2]{\textcolor{#1}{#2}}
\newcommand{\thicklightning}{%
  \mathord{%
    \text{% <- This wrapper prevents the crash
      \textpdfrender{%
        TextRenderingMode=FillStroke,
        LineWidth=0.3pt
      }{$\lightning$}%
    }%
  }%
}
\newcommand{\badstate}{\ensuremath{\thicklightning}}
\newcommand{\sysState}{\ensuremath{\mathsf{Z}}}
\newcommand{\bufferArray}[1]{\langle#1\rangle}
\newcommand{\racy}[1]{\ensuremath{\mathsf{racy}(#1)}}
\newcommand{\NumLitmusTests}{147}

\title{Making Sense of NCCL: An Operational Semantics for NVIDIA's Collective Communications Library}
\author{Max Stupple}
\email{max.stupple21@imperial.ac.uk}
\author{Alastair F. Donaldson}
\email{alastair.donaldson@imperial.ac.uk}
\author{Azalea Raad}
\email{azalea.raad@imperial.ac.uk}
\affiliation{%
  \department{Department of Computing}
  \institution{Imperial College London}
  \city{London}
  \country{UK}}
\authorsaddresses{Contact: Max Stupple,
  \href{mailto:max.stupple21@imperial.ac.uk}{max.stupple21@imperial.ac.uk}}
\begin{document}
\begin{abstract}
\label{sec:abstract}
The \nvidia Collective Communications Library (\nccl) provides communication between GPUs
and is the backend preferred by machine learning frameworks for distributed training when \nvidia hardware is available.
Despite its widespread use, its concurrency semantics remain under-documented:
interactions between communication calls, \cuda streams and \nccl command groups
can make even small programs difficult to reason about, risking deadlocks and undefined behaviour.

We present, to our knowledge, the first formal semantics for \nccl.
Our operational model describes how calls across ranks match to form communication operations,
the ordering guarantees between operations,
and the implicit synchronisation provided by command groups.
We developed the semantics through an iterative process combining close study of the documentation,
empirical testing and discussion with \nvidia engineers.
To drive this process, we designed a suite of \NumLitmusTests{} litmus tests,
each written to probe a specific question about command matching, ordering, synchronisation or buffer aliasing.
Each test was run using our custom testing framework that supports varied configurations of host threads, GPUs, streams and communicators,
and uses checkpointing and restart to continue testing when a test crashes or hangs.
We used this framework to execute each litmus test for up to one million iterations
and used the results to update and refine our model,
alongside the documentation and feedback from \nvidia engineers.
Our study exposes ambiguities in collective matching requirements
and shows why the ordering of grouped calls must distinguish matching from execution,
motivating three proposed changes to the \nccl User Guide,
which are under consideration by \nvidia.
We have also submitted proposals for selected litmus tests to be included upstream in \nvidia's \nccl Tests suite.
Our study makes previously undocumented behaviours explicit,
making knowledge gained through experimentation, source-code analysis and discussion with \nccl developers available to programmers.
\end{abstract}

\maketitle
\section{Introduction}
\label{sec:introduction}
The \nvidia Collective Communications Library (\nccl, read as ``nickel'')
is a vendor library for the \cuda programming model~\cite{nccl-overview,cuda},
primarily providing collective communication routines for multiple \nvidia GPUs,
whether within a single machine or across a multi-node cluster.
These routines are used to accelerate distributed machine learning and high-performance computing tasks,
and \nccl is compatible with a wide array of interconnects, network fabrics, and topologies.

Communication in \nccl is largely driven from the device side:
collectives run as \cuda kernels, and data can move directly between GPUs, or between a GPU and the network interface, without being staged through host memory.
This avoids much of the overhead of CPU-mediated communication.
For distributed workloads,
\nccl is the preferred backend of major machine learning frameworks such as PyTorch, TensorFlow, and JAX~\cite{pytorch-nccl,tensorflow-nccl,jax-nccl},
and typically outperforms alternative backends for GPU collectives~\cite[Section~``Which backend to use?'']{pytorch-nccl}.

\nccl is an important part of the modern distributed machine learning stack,
but its semantics are under-documented and under-studied.
Prior work has largely focused on performance rather than correctness~\cite{demystifying},
which is a problem because the library's core concepts are likely to be unfamiliar to many programmers,
risking unintentional misuse that can result in GPU hangs or silent errors.
Concepts such as connecting ranks together into \emph{communicators},
and the patterns involved in properly invoking communication routines across ranks,
will be most familiar to users experienced with the Message Passing Interface (\mpi)~\cite{mpi-standard},
from which \nccl borrows many concepts.
Users are also expected to be familiar with \cuda streams~\cite{cuda-streams}, which are used to order work.
Finally, \nccl introduces a way of \emph{grouping} operations together~\cite{nccl-docs-groups},
which has no direct \mpi analogue,
is critical to correct and efficient use of the library,
but is under-explained.

Each of these concepts must be explained clearly,
with minimal prior knowledge required of the reader,
in order to make the library accessible.
Otherwise, programmers may fail to determine,
for example,
whether a given program needs a group to avoid deadlock,
whether using a group could improve its performance,
or whether using a group would be incorrect because it introduces a data race.
Such nuances are not sufficiently clarified in the brief \nccl User Guide.

Beyond better \emph{intuitive descriptions} of these features,
we also need to \emph{precisely specify their behaviour}.
A technical manual or standard would typically offer a step up in precision over a user guide,
but neither is available for \nccl,
and even such a document would still suffer from the ambiguities inherent to natural language.
A well-established alternative in the literature is to give a \emph{formal semantics},
such as a memory model for concurrent behaviour~\cite{x86-tso,cpp-concurrency,herding-cats}.
\paragraph{Our contribution.}
In this work we present what we believe is the first formal semantics for \nccl.
Our approach has been to combine close study of the library and its documentation with extensive empirical testing,
which has allowed us to understand the intent behind the most common use cases
while also probing a rich variety of undocumented edge cases.
We have also worked directly with developers at \nvidia,
which is necessary to generalise from our observations to semantic guarantees.
The behaviours we observe may be only a subset of those the library allows,
since a library, language or protocol often permits more behaviours than are observed,
or even observable,
when testing a given version or implementation.
Based on a comprehensive study of \nccl's behaviours,
including a close reading of the \emph{\nccl User Guide},
the primary documentation for the library,
we present an \emph{operational semantics} of the library
which describes edge cases more precisely than the existing documentation while remaining concise.

To refine and validate the semantics,
and to understand the library's behaviour where it is undocumented,
we developed a toolchain for automated testing using \emph{litmus tests}
--- small but interesting \nccl programs designed to probe edge cases in the semantics.
We co-developed the test suite alongside the semantics,
running litmus testing campaigns throughout to inform its development:
observed behaviours prompted revisions to the semantics,
and the semantics in turn suggested new tests to run.
Our latest campaign comprises \NumLitmusTests{} tests
run for one million iterations or one hour of wall time each ---
whichever comes first ---
in order to expose any non-deterministic behaviours due to concurrency.
Throughout this process, and in the latest campaign,
the semantics has been validated against the behaviour of the real library
and aligns with all observations.

Our work also shows promise for practical impact on the library itself.
We have opened three pull requests proposing changes to the \nccl User Guide that clarify the ambiguities and inaccuracies identified in our study,
and are working with \nvidia to land these.
We have also contributed a batch of new conformance tests,
derived from a selection of our litmus tests,
for consideration for inclusion in the \nccl Tests suite~\cite{nccl-tests}.
In summary, our main contributions are:
\begin{enumerate}
    \item a rigorous study of the \nccl library,
          based on the available documentation, empirical analysis, and discussion with \nvidia engineers;
  \item the first---to our knowledge---formal semantics for \nccl
          as an operational model arising from this study;
    \item a toolchain for automated litmus testing of \nccl implementations,
          featuring performance optimisations that achieve high throughput,
          and checkpoint and restore mechanisms to cope with deadlocking tests;
    \item validation that our semantics describes library behaviours accurately in all scenarios tested; and
    \item a pathway to impact on the \nccl library,
          via proposed changes to its User Guide that clarify the ambiguities and inaccuracies identified in our study,
          and the contribution of test cases, extracted from our litmus tests, to the official test suite.
\end{enumerate}

The rest of the paper covers background and contributions (\cref{sec:overview}),
limitations of the \nccl User Guide and proposed fixes (\cref{sec:documentation}),
our operational semantics (\cref{sec:opsem}),
litmus testing methodology, results, and key findings (\cref{sec:litmus}),
related work (\cref{sec:related}),
and future work (\cref{sec:conclusion}).

\section{Overview}
\label{sec:overview}
We review the relevant technical background for understanding \nccl,
and overview the later technical sections of the paper.
\subsection{Background}\label{sec:ov-background}
\paragraph{\cuda and GPU Programming}
\cuda is a general purpose programming model for \nvidia GPUs~\cite{cuda}.
\cuda programs contain conventional functions that run on the CPU (the \emph{host}),
and \emph{kernels}: functions that run on a GPU (a \emph{device}).
During AI model training, for example, the host transfers training data to the GPU,
which computes gradients and updates model weights while the host prepares the next batch.
\emph{Latency hiding} is key to achieving high performance~\cite{cuda-overlap}, e.g.\ the time spent receiving the next batch of training data
can be hidden by overlapping the transfer
with the device's computation on the previous batch.
One feature that enables this is \cuda streams:
a stream enforces a first-in-first-out (FIFO) order on execution of enqueued kernels,
enforcing dependencies between kernels without the need to await their completion on the host side~\cite{cuda-streams}.
\paragraph{\mpi}
The Message Passing Interface (\mpi) is a widely used standard
for communication in distributed parallel programs~\cite{mpi-standard}.
It provides point-to-point (P2P) communication between processes,
as well as collective operations such as broadcasts and reductions~\cite[Chapters~4 and~7]{mpi-standard}.
A collective involves every rank in a predefined clique,
called a \emph{communicator}.
For example, distributed machine learning model training can use a collective
reduction to combine gradients computed by different workers~\cite{nccl-overview}.
\mpi provides nonblocking operations
that allow communication to overlap with independent computation~\cite[Section~4.7]{mpi-standard},
but the standard has no notion of \cuda streams,
so it cannot express a dependency between a communication routine and a kernel~\cite{mpix-stream}.
\cuda-aware \mpi implementations improve interoperability by directly operating on device memory~\cite{openmpi-cuda},
but do not enable ordering with respect to kernels by using streams.
The programmer must therefore coordinate communication with device-side computation by hand,
for example by blocking the host until a kernel has finished producing data before initiating a transfer.
This coordination can introduce synchronisation overhead,
undermining the latency hiding that streams are intended to enable.
\paragraph{\nccl}
The \nvidia Collective Communications Library (\nccl) addresses this problem.
It provides collective and point-to-point communication between GPUs,
whether connected to a single node
or distributed across several nodes in a cluster~\cite{nccl-overview}.
Its interface deliberately mirrors that of \mpi,
but integrates communication routines directly with the \cuda programming model~\cite{nccl-overview}:
each operation is associated with a \cuda stream,
placing communication kernels in the same FIFO as the kernels that produce and consume its data~\cite{nccl-docs-streams}.
A dependency that an \mpi programmer must enforce by blocking the host
is thus expressed through stream order alone.
\nccl also provides optimised routines for various GPU interconnects and network topologies,
achieving high bandwidth and low communication latency~\cite{nccl-overview,demystifying}.
It can be used alongside \mpi,
with \mpi coordinating host processes and \nccl handling GPU communication~\cite{nccl-docs-mpi}.
\paragraph{Litmus Tests}
Litmus tests are small programs that illustrate important behaviours in as few commands as possible.
\Cref{fig:transfer-broadcast} shows a small \nccl program in which two host threads manage two ranks to perform a simple exchange of data.

When writing litmus tests, we fix the number of threads,
and show the commands for each thread in a separate column.
As all transfers in \nccl concern \emph{buffers},
we show the initial values of buffers above the threads.
We write \(\seq{v}^N\) for a buffer of length \(N\) in which each element has value \(v\).
Buffers without an initial value are assumed to contain only 0s. 

We identify ranks by \(\rank_1\), \(\rank_2\) and so forth,
buffers local to \(\rank_i\) by \(\xbuff_i\), \(\ybuff_i\) and \(\zbuff_i\),
and communicator cliques and streams by \(\commId_i\) and \(\streamId_i\) respectively.
Beneath the threads, we describe the \emph{outcomes} of the litmus test
using logical statements about the program state on normal termination.
An outcome may be \emph{required} (\demand) to hold in \emph{every} execution of the program,
\emph{allowed} (\accept) to hold in \emph{at least one} execution,
or \emph{not allowed} (\reject) to hold in \emph{any} execution.
Where the program may not terminate normally,
we describe the possible behaviours explicitly.
\begin{litmusfigure}
  \litmustest{\xbuff_1 \equiv \bufferArray{1}^N}{
    \inarrIIs{
      \ncclSend{\rank_1}{\rank_2}{\xbuff_1}{\commId_1}{\streamId_1};\\
      \ncclBroadcastPeer{\rank_1}{\rank_2}{\ybuff_1}{\commId_1}{\streamId_1}
    }{
      \ncclRecv{\rank_2}{\rank_1}{\xbuff_2}{\commId_1}{\streamId_2};\\
      \ncclBroadcastRoot{\rank_2}{\xbuff_2}{\ybuff_2}{\commId_1}{\streamId_2}
    }
  }
  \par\smallskip
  $\xbuff_1 \equiv \xbuff_2 \equiv \ybuff_1 \equiv \ybuff_2 \equiv \bufferArray{1}^N$ \demand
  \caption{Simple example of a P2P transfer followed by a broadcast, with strict ordering.}
  \label{fig:transfer-broadcast}
  \Description[Litmus test in which a rank receives a buffer and then broadcasts its contents.]{In this two-rank litmus test, rank 1 sends a buffer of ones to rank 2, then joins a broadcast rooted at rank 2.
  Rank 2 uses the buffer it just received as the broadcast source.
  All four buffers must finish with ones.}
\end{litmusfigure}

The litmus test in \cref{fig:transfer-broadcast} can be read as follows:
buffer \(\xbuff_1\) on \(\rank_1\) is initialised with all 1s;
all other buffers contain only zeroes.
Thread 1 instructs \(\rank_1\) to send buffer \(\xbuff_1\) to \(\rank_2\),
using communicator \(\commId_1\) and stream \(\streamId_1\),
then to receive a broadcast (as a peer) from \(\rank_2\) into buffer \(\ybuff_1\) using the same communicator and stream.
Thread 2 instructs \(\rank_2\) to receive data from \(\rank_1\) into \(\xbuff_2\),
then to perform a broadcast (as the root) of \(\xbuff_2\) to all peers 
in communicator \(\commId_1\),
which also copies the data locally to \(\ybuff_2\).
Finally, it is required that all four buffers \(\xbuff_1\), \(\xbuff_2\),
\(\ybuff_1\) and \(\ybuff_2\) are filled with 1s when the program finishes.
\subsection{Problems with the \nccl User Guide}
Our study exposes several problems with the \nccl User Guide,
which we summarise here and examine in detail in \cref{sec:documentation}.
The User Guide~\cite{nccl-docs} is the primary documentation for \nccl,
and the only documentation beyond the codebase itself.
It provides a high-level overview of the features of the library,
alongside code snippets that show how these features are used.
It also includes an API reference giving type information for all exposed types and functions.

However, explanations and examples of the User Guide cover only the most common programming patterns.
Little guidance is provided to programmers as to the behaviour of more subtle patterns:
there are large classes of \nccl programs (often exemplified by programs of ten commands or fewer)
whose behaviour the User Guide does not determine,
such as shown later in \cref{fig:reduce-operator-mismatch}.

In \cref{sec:documentation} we discuss the three most significant issues with the User Guide:
a lack of clarity about how individual calls across ranks combine to form a complete collective operation;
an inconsistent description of how commands are ordered within \nccl's command groups;
and a special case for point-to-point commands within a group,
where it is unclear which commands the programmer may rely on to execute in order.
We propose a concrete change to the documentation for each,
so that users can understand these parts of the library without extensive testing of their own.
For the first two, we have contributed fixes directly;
for the third, we have proposed two options and are in discussion with \nvidia about which is intended.
\subsection{Operational Semantics}
\label{sec:ov-opsem}
While our proposed documentation changes improve clarity,
a full specification of the behaviour of the NCCL library is still needed
to ensure that all edge cases are explained.
In \cref{sec:opsem} we present a comprehensive operational semantics
for the collective and point-to-point communication operations of \nccl,
together with the relevant \cuda synchronisation primitives.
Our semantics describes the \emph{ordering guarantees} that the library itself provides to \nccl users,
as well as those that stem from \cuda streams,
which every \nccl communication command must use.
Building on \cite{correctness-nccl}, which introduced the concept of \emph{command matching} for \nccl,
we give the first formal description of how \nccl calls on distinct ranks are matched
to form a complete operation across two or more ranks.
We also give the first formal description of the re-orderings admitted by \emph{group calls}.

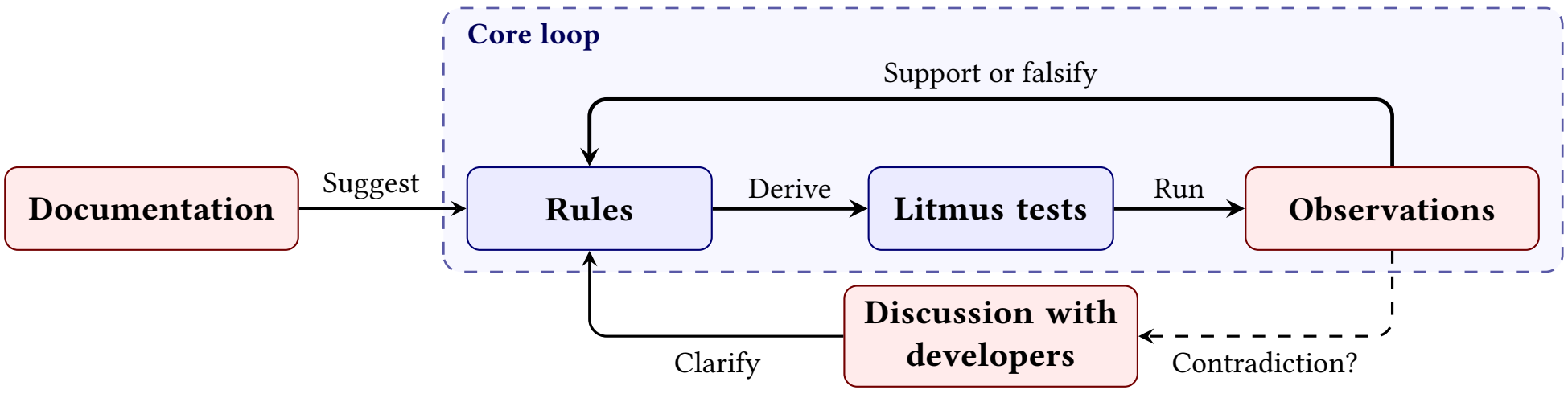
\begin{figure}[tbp]
  \centering
  \begin{tikzpicture}[
  font=\footnotesize,
  source/.style={rectangle, rounded corners=3pt,
    draw=red!45!black, fill=red!8, align=center,
    text width=2.2cm, minimum height=.68cm, inner sep=3pt},
  process/.style={rectangle, rounded corners=3pt, draw=blue!45!black,
    fill=blue!8, align=center, text width=1.8cm,
    minimum height=.68cm, inner sep=3pt},
  flow/.style={->, >=stealth, semithick, rounded corners=4pt},
  core/.style={flow, line width=.9pt},
  label/.style={font=\scriptsize, align=center, inner sep=2pt}
]
  \node[source] (docs) at (0,0) {\textbf{Documentation}};
  \node[process] (rules) at (3.6,0) {\textbf{Rules}};
  \node[process] (tests) at (6.9,0) {\textbf{Litmus tests}};
  \node[source] (outcomes) at (10.2,0) {\textbf{Observations}};
  \node[source] (team) at (6.9,-1.05)
    {\textbf{Discussion with\\developers}};
  \draw[flow] (docs.east) -- (rules.west);
  \coordinate (loop-entry) at (2.4,0);
  \path (docs.east) -- node[label, above, text width=1cm]
    {Suggest} (loop-entry);
  \draw[core] (rules.east) -- node[label, above, text width=1.2cm]
    {Derive} (tests.west);
  \draw[core] (tests.east) -- node[label, above, text width=1.3cm]
    {Run} (outcomes.west);
  \draw[core] (outcomes.north) -- (10.2,.9)
    -- node[label, above] {Support or falsify}
    (3.6,.9) -- (rules.north);
  \draw[flow, dashed] (outcomes.south) -- (10.2,-1.05)
    -- (team.east);
  \node[label, anchor=north, text width=2cm] at (9.15,-1.1)
    {Contradiction?};
  \draw[flow] (team.west) -- (3.6,-1.05) -- (rules.south);
  \node[label, anchor=north, text width=2cm] at (4.65,-1.1)
    {Clarify};
  \begin{pgfonlayer}{background}
    \draw[rounded corners=4pt, dashed, draw=blue!30!gray,
      fill=blue!3, line width=.5pt] (2.4,-.52) rectangle (11.6,1.65);
  \end{pgfonlayer}
  \node[label, anchor=north west, text=blue!35!black]
    at (2.52,1.61) {\textbf{Core loop}};
\end{tikzpicture}
  \caption{Empirical development process.}
  \label{fig:empirical-process}
  \Description[Flowchart showing how litmus tests and developer feedback refine candidate rules for NCCL.]{The flowchart starts with candidate rules drawn from the NCCL documentation.
  In the core loop, the researchers derive litmus tests from the rules, run them, and use the observations to support or falsify the rules.
  If an observation suggests a contradiction, the researchers discuss it with the library's developers and use their clarification to refine the rules.}
\end{figure}

We developed our semantics via an iterative empirical process (\cref{fig:empirical-process}),
informed by three incomplete sources of truth:
\begin{enumerate*}[label=(\alph*)]
  \item \parahead{The \nccl User Guide.}
        The documentation provided by \nvidia is a helpful, concise reference for the library.
        Although it is not sufficiently detailed to imply a full semantics,
        it was enough for us to form initial hypotheses,
        and to cross-check our later work.
  \item \parahead{Empirical testing.}
        By constructing and running a suite of litmus tests, we tested whether our semantics accurately predicts the behaviour of \nccl,
        especially for programs whose expected outcome the documentation does not clearly state.
        However, for programs with non-deterministic outcomes,
        testing may observe only a subset of the executions admitted by the model,
        and testing alone cannot distinguish a bug in the version of \nccl tested from intended behaviour.
  \item \parahead{Discussion with members of the \nccl team.}
        By discussing our hypotheses and findings with the developers of \nccl at \nvidia,
        we resolved ambiguities and inconsistencies between our empirical observations
        and the rules implied by the documentation.
\end{enumerate*}

\Cref{fig:empirical-process} illustrates the essence of this development cycle.
In general, our goal was to ensure that our semantics agreed with at least two sources of truth:
if it agreed with both the documentation and our empirical observations, we accepted it;
if it disagreed with both, we revised it;
and if it was consistent with one but not the other,
we sought clarification from the \nccl team.
\subsection{Litmus Testing Framework}
\label{sec:ov-litmus}
To ensure the semantics is empirically grounded,
we designed a comprehensive suite of litmus tests (as introduced by \cref{fig:transfer-broadcast} in \cref{sec:ov-background}) that exhibit key \nccl behaviours,
and built a framework to run them.
\Cref{sec:litmus} describes the framework and our experiments in full.

Our complete suite comprises \NumLitmusTests{} such tests,
covering command matching, grouping and host ownership, point-to-point ordering,
dependencies and synchronisation, communicator interaction, buffer aliasing and collective values
(\cref{fig:litmus-overview}).
The tests are written in a domain-specific language (DSL) that allows them to be expressed
more clearly and concisely than would be possible if they were written directly in \cuda;
the notation of \cref{sec:ov-background}, which we use throughout this paper, follows this DSL.
The grammar of the simplified language used in the semantics is given in \cref{sec:opsem-preliminaries}.

Efficient litmus testing for \nccl is challenging for two reasons.
First, launching a fresh \cuda process for every test incurs a large fixed overhead.
Second, many tests deliberately exercise unusual or erroneous combinations of \nccl operations,
which may hang the process that runs them.
Our framework therefore runs tests in-process,
achieving high throughput,
with a daemon that detects when the runner has hung
to restart it from a checkpoint.

We have contributed selected litmus tests to be considered for inclusion in \nvidia's own \nccl Tests suite,
to improve regression testing of the library implementation.

\section{Problems with the \nccl Documentation}
\label{sec:documentation}
The user guide for \nccl~\cite{nccl-docs} explains the basic operations provided by the library,
and lays out a number of rules programmers must follow in order to ensure their programs are correct.
Although sacrifices in precision and completeness in favour of brevity and accessibility are to be expected from a user guide,
the lack of a separate, more complete technical manual makes any gaps or errors much more serious.
We have therefore identified areas of the documentation that are too weak, ambiguous, or misleading,
and opened three pull requests to the \nccl GitHub repository~\cite{nccl-docs-pr-matching,nccl-docs-pr-groups,nccl-docs-pr-communicators} to rectify these shortcomings ---
these are under review by the \nccl team.
\subsection{Command Matching}
\label{sec:command-matching}
A key idea when using \nccl is that, to perform a collective,
all the ranks within the communicator clique must agree on the operation to be performed.
The user guide describes how collectives should be called across all participating ranks,
and what happens if the user gets this wrong:
\begin{ncclquote}{\href{https://docs.nvidia.com/deeplearning/nccl/archives/nccl_2323/user-guide/docs/usage/collectives.html\#collective-operations}{Using NCCL\guidepathsep Collective Operations}}
  Collective operations have to be called for each rank (hence CUDA device), using the same count and the same datatype, to form a complete collective operation. Failure to do so will result in undefined behavior, including hangs, crashes, or data corruption.
\end{ncclquote}
Similarly, to perform a point-to-point transfer, \nccl specifies that ranks must make ``corresponding'' send and receive calls:
\begin{ncclquote}{\href{https://docs.nvidia.com/deeplearning/nccl/archives/nccl_2323/user-guide/docs/usage/p2p.html\#two-sided-communication}{Using NCCL\guidepathsep Point-to-point communication\guidepathsep Two-sided communication}}
  Any point-to-point communication needs two NCCL calls: a call to \texttt{ncclSend()} on one rank and a corresponding \texttt{ncclRecv()} on the other rank, with the same count and data type.
\end{ncclquote}
We can observe an obvious commonality between these two rules,
namely that in either case it is necessary for calls to agree on the type and number of elements to be transferred.

Given the ubiquity of this pattern within \nccl,
this should be explained explicitly, and deserves a name.
In \mpi,
this is called \emph{matching};
it only seems sensible that \nccl should use the same terminology.
A reasonable definition for command matching in \nccl could be:
\begin{definition}[Command matching]
  A set of collective calls to all ranks in a communicator \emph{matches} so long as
  \begin{enumerate*}
    \item all calls are for the same operation (e.g. broadcast); and
    \item all calls agree on the count and data type.
  \end{enumerate*}
  Similarly, a pair of send/receive calls between peers within a communicator match if they agree on the count and data type.
  When calls between ranks cannot match, this results in undefined behaviour.
\end{definition}
However, hiding under the surface are a number of ambiguities, for example:
can the calls in \cref{fig:reduce-operator-mismatch} match?
\begin{litmusfigure}
  \litmustest{
    \xbuff_1 \equiv \bufferArray{2}^N,\quad \xbuff_2 \equiv \bufferArray{3}^N
  }{
    \inarrIIs{
      \ncclReduceRoot{\rank_1}{\xbuff_1}{\ybuff_1}{\commId_1}{\streamId_1}{\mathsf{sum}}
    }{
      \ncclReducePeer{\rank_2}{\rank_1}{\xbuff_2}{\commId_1}{\streamId_2}{\mathsf{product}}
    }
  }
  \caption{Reduction calls with mismatched reduction operators.}
  \label{fig:reduce-operator-mismatch}
  \Description[Reduction litmus test in which the root requests a sum and its peer requests a product.]{This litmus test pairs two reduction calls that specify different operators.
  Rank 1, the root, supplies twos and requests a sum.
  Rank 2 supplies threes and requests a product.
  The figure leaves the result unspecified.}
\end{litmusfigure}

To most readers this would seem unreasonable,
given that they disagree on the reduce function.
However, \nccl explicitly documents that command arguments are ignored in some cases:
for example, it is mandatory to provide a source buffer for all broadcast calls,
but this is ignored for all ranks except the root.
In one test, we observed behaviour consistent with the reduce function being ignored on non-root ranks.
However, we believe this is actually undefined behaviour,
and it is merely a coincidence that we observe such a pattern.
This issue is discussed further in \cref{sec:test-suite-overview}.

There is thus a clear need to specify whether disagreements are acceptable,
and follow some resolution procedure (such as using the call to the root rank as the source of truth),
or if such disagreements are illegal and constitute undefined behaviour.
Similarly, it should be clarified that ranks must agree on who the root should be,
for any collectives that require a root.
\proposal{Clarify whether auxiliary arguments are also required for collectives to match.}
\subsection{Group Calls}
\label{sec:group-calls}
Our analysis of the \nccl user guide, and of the library as a whole,
revealed \emph{command grouping} as the most confusing, least well-explained aspect of the API.
The user guide page on group calls begins with an overview of the three uses of command groups:
\begin{ncclquote}{\href{https://docs.nvidia.com/deeplearning/nccl/archives/nccl_2323/user-guide/docs/usage/groups.html\#group-calls}{Using NCCL\guidepathsep Group Calls}}
  Group functions (\texttt{ncclGroupStart}/\texttt{ncclGroupEnd}) can be used to merge multiple calls into one. This is needed for three purposes: managing multiple GPUs from one thread (to avoid deadlocks), aggregating communication operations to improve performance, or merging multiple send/receive point-to-point operations (see Point-to-point communication section).
\end{ncclquote}
What is not clear is \emph{why} these uses belong together,
as opposed to supporting each use case via a separate library feature.
Especially strong justification is required for mixing usages \emph{required} for correctness (``to avoid deadlocks'')
with \emph{optional} performance optimisations,
as overeager attempts to use groups to optimise performance could introduce bugs.
The user guide discusses two models for understanding group calls,
but should be consolidated around one idea that makes it clear what grouping means from the programmer's point of view.

One way of understanding groups is to view them as \emph{merging} several calls into a single operation.
For example:
\begin{ncclquote}{\href{https://docs.nvidia.com/deeplearning/nccl/archives/nccl_2323/user-guide/docs/usage/groups.html\#management-of-multiple-gpus-from-one-thread}{Using NCCL\guidepathsep Group Calls\guidepathsep Management of Multiple GPUs from One Thread}}
  To define that these calls are part of the same collective operation, \texttt{ncclGroupStart} and \texttt{ncclGroupEnd} should be used:
\begin{guidelisting}
ncclGroupStart();
for (int i=0; i<nLocalDevs; i++) {
  ncclAllReduce(..., comm[i], stream[i]);
}
ncclGroupEnd();
\end{guidelisting}
  This will tell NCCL to treat all calls between \texttt{ncclGroupStart} and \texttt{ncclGroupEnd} as a single call to many devices.
\end{ncclquote}
\begin{ncclquote}{\href{https://docs.nvidia.com/deeplearning/nccl/archives/nccl_2323/user-guide/docs/usage/p2p.html\#two-sided-communication}{Using NCCL\guidepathsep Point-to-point communication\guidepathsep Two-sided communication}}
  Multiple calls to \texttt{ncclSend()} and \texttt{ncclRecv()} targeting different peers can be fused together with \texttt{ncclGroupStart()} and \texttt{ncclGroupEnd()} to form more complex communication patterns
\end{ncclquote}
The other way to view groups is as a mechanism for allowing calls made by a single thread to make progress independently, or occur seemingly at once:
\begin{ncclquote}{\href{https://docs.nvidia.com/deeplearning/nccl/archives/nccl_2323/user-guide/docs/usage/groups.html\#aggregated-operations-2-2-and-later}{Using NCCL\guidepathsep Group Calls\guidepathsep Aggregated Operations (2.2 and later)}}
  The group semantics can also be used to have multiple collective operations performed within a single NCCL launch.
\end{ncclquote}
\begin{ncclquote}{\href{https://docs.nvidia.com/deeplearning/nccl/archives/nccl_2323/user-guide/docs/usage/p2p.html\#two-sided-communication}{Using NCCL\guidepathsep Point-to-point communication\guidepathsep Two-sided communication}}
  Point-to-point calls within a group will be blocking until that group of calls completes, but calls within a group can be seen as progressing independently, hence should never block each other.
\end{ncclquote}
While a mental model of merging several calls into one works for point-to-point operations,
it does not apply to collectives in general,
as collective calls within a group may either be part of the same operation,
or distinct operations,
depending on whether or not they can be matched.
On the other hand, the view that groups enable concurrent progress for calls applies in all cases:
when grouping point-to-point calls,
we can view the calls as progressing independently, enabling additional communication patterns;
when grouping collective calls to multiple ranks that should match,
we can view the call to each rank as being issued independently, without any ordering requirement;
and when grouping distinct collective calls (which typically target a single rank),
we can once again view each collective as executing independently without any ordering.
\proposal{Consistently describe group calls as enabling independent progress for many commands issued by a single thread.}
The main caveat here is that point-to-point and collective commands follow subtly different rules for the exact way in which their progress and execution may be concurrent.
Consider \cref{fig:p2p-across-collective} and \cref{fig:collective-order}.
The reason why the latter is not allowed while the former is acceptable is that collectives are additionally required to \emph{match} in the order written,
even though they may \emph{execute} out of order.
\begin{litmusfigure}[bp]
  \begin{subfigure}{\linewidth}
  \centering
  \phantomsubcaption\label{fig:p2p-across-collective}
  \litmustest{\xbuff_1 \equiv \bufferArray{1}^N,\quad \xbuff_2 \equiv \bufferArray{2}^N,\quad \zbuff_1 \equiv \bufferArray{3}^N}{
    \inarrIIs{
      \groupCmd\{\\
      \quad\ncclSend{\rank_1}{\rank_2}{\xbuff_1}{\commId_1}{\streamId_1};\\
      \quad\ncclBroadcastRoot{\rank_1}{\zbuff_1}{\zbuff_1}{\commId_1}{\streamId_1};\\
      \quad\ncclRecv{\rank_1}{\rank_2}{\ybuff_1}{\commId_1}{\streamId_1}\\
      \}
    }{
      \groupCmd\{\\
      \quad\ncclSend{\rank_2}{\rank_1}{\xbuff_2}{\commId_1}{\streamId_2};\\
      \quad\ncclBroadcastPeer{\rank_2}{\rank_1}{\zbuff_2}{\commId_1}{\streamId_2};\\
      \quad\ncclRecv{\rank_2}{\rank_1}{\ybuff_2}{\commId_1}{\streamId_2}\\
      \}
    }
  }
  \par\smallskip
  $\ybuff_1 \equiv \bufferArray{2}^N,\quad
    \ybuff_2 \equiv \bufferArray{1}^N,\quad
    \zbuff_1 \equiv \zbuff_2 \equiv \bufferArray{3}^N$ \demand
\end{subfigure}

  \par\medskip
  \begin{subfigure}{\linewidth}
  \centering
  \phantomsubcaption\label{fig:collective-order}
  \litmustest{\xbuff_1 \equiv \bufferArray{1}^N,\quad \ybuff_1 \equiv \bufferArray{2}^N,\quad \zbuff_1 \equiv \zbuff_2 \equiv \bufferArray{3}^N}{
    \inarrIIs{
      \groupCmd\{\\
      \quad\ncclBroadcastRoot{\rank_1}{\ybuff_1}{\ybuff_1}{\commId_1}{\streamId_1};\\
      \quad\ncclSend{\rank_1}{\rank_2}{\xbuff_1}{\commId_1}{\streamId_1};\\
      \quad\ncclAllReduce{\rank_1}{\zbuff_1}{\zbuff_1}{\commId_1}{\streamId_1}{\mathsf{sum}}\\
      \}
    }{
      \groupCmd\{\\
      \quad\ncclAllReduce{\rank_2}{\zbuff_2}{\zbuff_2}{\commId_1}{\streamId_2}{\mathsf{sum}};\\
      \quad\ncclRecv{\rank_2}{\rank_1}{\xbuff_2}{\commId_1}{\streamId_2};\\
      \quad\ncclBroadcastPeer{\rank_2}{\rank_1}{\ybuff_2}{\commId_1}{\streamId_2}\\
      \}
    }
  }
  \par\smallskip
  \textit{Undefined behaviour.}
\end{subfigure}

  \caption{(\subref{fig:p2p-across-collective}) above: flexible matching within a group for P2P commands;
  (\subref{fig:collective-order}) below: collectives must match in order, even when grouped.}
  \label{fig:group-matching-comparison}
  \Description[Two litmus tests comparing how point-to-point and collective commands match within groups.]{Two litmus tests illustrate matching within groups.
  In the upper test, each rank groups a send, a broadcast and a receive, in that order.
  The ranks must exchange ones and twos, and both must get threes from the broadcast.
  In the lower test, rank 1 groups a broadcast, a send and an all-reduce.
  Rank 2 groups the all-reduce, the receive and the broadcast.
  Reversing the collective order gives undefined behaviour.}
\end{litmusfigure}

\begin{ncclquote}{\href{https://docs.nvidia.com/deeplearning/nccl/archives/nccl_2323/user-guide/docs/usage/groups.html\#group-operation-ordering-semantics}{Using NCCL\guidepathsep Group Calls\guidepathsep Group Operation Ordering Semantics}}
  Although NCCL group allows different operations to be issued in one shot,
  users still need to guarantee the same issuing order of the operations among different GPUs
  no matter whether the operations are issued to the same or different communicators.
\end{ncclquote}
It should also be made explicit that while the issue order must be consistent,
this will not lead to ordered execution,
as in the following example the two broadcasts access the same buffer without synchronisation,
meaning this is a data race and has undefined behaviour.
\begin{compactlitmus}
  \litmustest{
    \xbuff_1 \equiv \bufferArray{7}^N,\quad \ybuff_1 \equiv \bufferArray{3}^N,\quad
    \xbuff_2 \equiv \bufferArray{0}^N
  }{
    \inarrIIs{
      \groupCmd\{\\
      \quad\ncclBroadcastRoot{\rank_1}{\xbuff_1}{\xbuff_1}{\commId_1}{\streamId_1};\\
      \quad\ncclBroadcastRoot{\rank_1}{\ybuff_1}{\ybuff_1}{\commId_1}{\streamId_1}\\
      \}
    }{
      \groupCmd\{\\
      \quad\ncclBroadcastPeer{\rank_2}{\rank_1}{\xbuff_2}{\commId_1}{\streamId_2};\\
      \quad\ncclBroadcastPeer{\rank_2}{\rank_1}{\xbuff_2}{\commId_1}{\streamId_2}\\
      \}
    }
  }
  \par\addvspace{\smallskipamount}
  {\small\centering
    $\xbuff_2 \equiv \bufferArray{3}^N$ \accept\qquad
    $\xbuff_2 \equiv \bufferArray{7}^N$ \accept\par
    \textit{Undefined behaviour.}\par}
\Description[Litmus test in which two grouped broadcasts race to write the same receive buffer.]{In this litmus test, rank 1 groups two broadcasts, first from a buffer of sevens and then from a buffer of threes.
Rank 2 uses the same receive buffer for both broadcasts.
The two writes can race, so the behaviour is undefined.
The figure marks both threes and sevens in the receive buffer as allowed outcomes.}
\end{compactlitmus}

On the other hand, point-to-point commands may match out of order:
\begin{ncclquote}{\href{https://docs.nvidia.com/deeplearning/nccl/archives/nccl_2323/user-guide/docs/usage/p2p.html\#two-sided-communication}{Using NCCL\guidepathsep Point-to-point communication\guidepathsep Two-sided communication}}
  \phantomsection\label{quote:p2p-ordering}
  It is therefore important to merge calls that need to progress concurrently to avoid deadlocks. The only exception is point-to-point calls within a group targeting the same peer, which are executed in order.
\end{ncclquote}
\begin{wrapfigure}{R}{0.56\textwidth}
  \centering\small
  \litmustest{
    \xbuff_1 \equiv \bufferArray{7}^N,\quad \xbuff_2 \equiv \bufferArray{3}^N,\quad
    \ybuff_1 \equiv \ybuff_2 \equiv \bufferArray{0}^N
  }{
    \inarrIIs{
      \groupCmd\{\\
      \quad\ncclSend{\rank_1}{\rank_2}{\xbuff_1}{\commId_1}{\streamId_1};\\
      \quad\ncclRecv{\rank_1}{\rank_2}{\ybuff_1}{\commId_1}{\streamId_1}\\
      \}
    }{
      \groupCmd\{\\
      \quad\ncclSend{\rank_2}{\rank_1}{\xbuff_2}{\commId_1}{\streamId_2};\\
      \quad\ncclRecv{\rank_2}{\rank_1}{\ybuff_2}{\commId_1}{\streamId_2}\\
      \}
    }
  }
  \par\addvspace{\smallskipamount}
  {\small\centering
    $\xbuff_1 \equiv \ybuff_2 \equiv \bufferArray{7}^N,\quad
     \xbuff_2 \equiv \ybuff_1 \equiv \bufferArray{3}^N$ \demand\par}
  \caption{Independent progress of grouped sends and receives enables a two-rank exchange.}
  \label{fig:grouped-exchange}
  \Description[Litmus test in which two ranks exchange buffers by each grouping a send followed by a receive.]{In this exchange litmus test, each rank groups a send to its peer followed by a receive from that peer.
  Rank 1 sends sevens and rank 2 sends threes.
  The required outcome is threes in the receive buffer on rank 1 and sevens in the receive buffer on rank 2.}
\end{wrapfigure}

However, this exception is ambiguous, which can mislead an unfamiliar reader.
Firstly, this guarantee only applies between pairs of sends or pairs of receives,
as clearly evidenced in \cref{fig:grouped-exchange}, adapted from the documentation example ``Sendrecv''~\cite{nccl-docs-sendrecv}:
this example would deadlock otherwise.

Secondly, it is unclear whether this ordering should apply \emph{across} streams.
Commands that target different streams typically have no guaranteed order in the absence of synchronisation (either explicitly or due to grouping).
However, the above quote could be read as implying that grouped point-to-point calls targeting the same peer are ordered \emph{across} streams.
On the one hand, such a guarantee would be surprising;
on the other, our testing produced no evidence against it,
and inspection of the \nccl source code revealed a cross-stream FIFO for such P2P commands that is sufficient to enforce this guarantee.
If it is intended, the documentation should say so by stating that the calls will execute ``in order, even across streams''.
If it is not, it should instead state that they will execute in \emph{stream-}order.
\proposal{\label{prop:grouped-p2p-ordering}Clarify the conditions for grouped point-to-point commands to be executed in order.}

\section{Operational Semantics}
\label{sec:opsem}
We present a formal \emph{operational semantics} for a simplified domain specific language based on \nccl and related parts of \cuda.
To this end, in \cref{sec:opsem-preliminaries} we present preliminary definitions required to describe \nccl programs and network configurations.
Owing to an \emph{unresolved ambiguity} in the \nccl documentation, parts of the \nccl semantics are open to interpretation. 
To address this and account for both interpretations, we present two variants of the \nccl operational semantics. 
Specifically, in \cref{sec:opsem-transitions} we present the semantics modelling the \emph{stronger} reading of the documentation, and in \cref{sec:simplified-transitions} we present an alternative semantics modelling the \emph{weaker} interpretation.
\subsection{\nccl Preliminaries}
\label{sec:opsem-preliminaries}
We make several simplifying assumptions about \nccl programs:
we model communicators as static collections of ranks,
rather than dynamic ones which may be resized during execution;
we assume the number of host program threads is fixed;
and assume a pre-defined set of fixed-size buffers,
rather than memory that may be indexed arbitrarily.
Such assumptions are reasonable as programs in which the number or configuration of threads and ranks varies can be reasoned about by instead considering the maximum number of threads or ranks,
and fixed buffer sizes are common in \nccl programs.
\paragraph{Threads, Ranks and Buffers}
We assume a system with a fixed number of CPU \emph{threads} \(\nThreads\),
and some fixed number of CUDA devices (\emph{ranks}) \(\nRanks\).
We write \(\thread \in \Threads \defeq \{1..\nThreads\}\) for the set of thread identifiers,
and likewise \(\rank \in \Ranks \defeq \{1..\nRanks\}\) for the set of rank identifiers.
We model the memory as a set of disjoint \emph{buffers},
where each buffer has a fixed size and is local to exactly one rank.
We assume a fixed set of \emph{buffer indices},
\(\buffId \in \{1..\nBuffIndices\}\),
and assume there to be a buffer for each rank at each index. 
That is,  a buffer is \emph{uniquely identified} by its rank $\rank$ and index $\buffId$: 
\(\BuffIds \ni \gid{\buffId} \defeq (\rank, \buffId)\).
Each buffer identifier is associated with a buffer (array) of \emph{values}, \(\Buffs \defeq \close\Vals\),
where \(\Vals \defeq \mathbb{B}^{32}\) is the set of 32-wide bit vectors.
We define \emph{memory} as a mapping from buffer identifiers to buffers:
\(\mem \in \Mems \defeq \BuffIds \rightarrow \Buffs\).
\paragraph{Stream and Communicator Identifiers}
We assume a fixed set of \emph{stream indices}
\(\streamId \in \{1..\nStreamIndices\}\)
and assume that there exists on each rank a \cuda stream for each index.
Therefore, a stream is \emph{uniquely identified} by its rank $\rank$ and index $\streamId$: 
\(\StreamIds \ni \gid{\streamId} \defeq (\rank, \streamId)\).
We further assume a fixed set of \emph{communicator identifiers}
\(\commId \in \CommIds \defeq \{1..\nComms\}\).
A \emph{\cuda event} is a named marker used to track stream progress.
For simplicity,  we assume all event names belong to the set of natural numbers:
\(\eventId \in \EventIds \defeq \mathbb{N}\).
We assume that we can always find a fresh \(\eventId\) when needed,
that is, we can always provide a new identifier that is not already used to identify any other event.
\begingroup
\newcommand{\helperArg}[2]{\tikzmarknode{#1}{#2}}
\let\helperCmdName\ncclCmdName
\begin{figure}[bp]
\centering
\begin{tikzpicture}[remember picture,
 lab/.style={font=\footnotesize,align=center,inner sep=0.5pt,outer sep=0pt},
 arr/.style={-{Stealth[length=1.4mm]},thin,black!65},
 every node/.style={outer sep=0.5pt},
 every tikzmarknode/.style={outer sep=0.5pt}]
\begin{scope}[xshift=-3.1cm]
\node[font=\normalsize,inner sep=0pt] at (0,0) {\begingroup
  \renewcommand{\ncclCmdName}[1]{\tikzmarknode{cn}{\helperCmdName{#1}}}%
  $\ccmd = \ncclReduceRoot{\helperArg{cr}{\rank}}{\helperArg{cb1}{\buffId_1}}{\helperArg{cb2}{\buffId_2}}{\helperArg{cq}{\commId}}{\helperArg{cs}{\streamId}}{\helperArg{cf}{\reduceOp}}$
  \endgroup};
\node[lab] (cnl) at (-1.9,0.52) {$\getType{\ccmd}$};
\node[lab] (crl) at (-0.45,0.52) {$\getRank{\ccmd}$};
\node[lab] (cql) at (1.05,0.52) {$\getComm{\ccmd}$};
\node[lab] (cfl) at (2.5,0.52) {$\getOp{\ccmd}$};
\node[lab] (cb1l) at (-0.9,-0.52) {$\getBuffSrc{\ccmd}$};
\node[lab] (cb2l) at (0.65,-0.52) {$\getBuffDst{\ccmd}$};
\node[lab] (csl) at (2.25,-0.52) {$\getStream{\ccmd}$};
\foreach \a/\b/\dx in {cnl/cn/0pt,crl/cr/0pt,cql/cq/0pt,cfl/cf/0pt}
 {
  \coordinate (helper-start) at ([xshift=\dx]\a.south);
  \coordinate (helper-end) at (\b.center |- 0,0.23);
  \draw[arr,overlay] (helper-start)
    .. controls ($(helper-start)!0.18!(helper-end)+(0,-0.14)$)
    and ($(helper-start)!0.82!(helper-end)+(0,0.11)$)
    .. (helper-end);
 }
\foreach \a/\b/\dx in {cb1l/cb1/0pt,cb2l/cb2/0pt,csl/cs/0pt}
 {
  \coordinate (helper-start) at ([xshift=\dx]\a.north);
  \coordinate (helper-end) at (\b.center |- 0,-0.21);
  \draw[arr,overlay] (helper-start)
    .. controls ($(helper-start)!0.18!(helper-end)+(0,0.14)$)
    and ($(helper-start)!0.82!(helper-end)+(0,-0.11)$)
    .. (helper-end);
 }
\end{scope}
\begin{scope}[xshift=3.1cm]
\node[font=\normalsize,inner sep=0pt] at (0,0) {\begingroup
  \renewcommand{\ncclCmdName}[1]{\tikzmarknode{pn}{\helperCmdName{#1}}}%
  $\pcmd = \ncclSend{\helperArg{pr1}{\rank_1}}{\helperArg{pr2}{\rank_2}}{\helperArg{pb}{\buffId}}{\helperArg{pq}{\commId}}{\helperArg{ps}{\streamId}}$
  \endgroup};
\node[lab] (pnl) at (-1.45,0.52) {$\getType{\pcmd}$};
\node[lab] (pr2l) at (0,0.52) {$\getRankDst{\pcmd}$};
\node[lab] (pql) at (1.65,0.52) {$\getComm{\pcmd}$};
\node[lab] (pr1l) at (-0.9,-0.52) {$\getRankSrc{\pcmd}$};
\node[lab] (pbl) at (0.65,-0.52) {$\getBuff{\pcmd}$};
\node[lab] (psl) at (2.25,-0.52) {$\getStream{\pcmd}$};
\foreach \a/\b/\dx in {pnl/pn/0pt,pr2l/pr2/0pt,pql/pq/0pt}
 {
  \coordinate (helper-start) at ([xshift=\dx]\a.south);
  \coordinate (helper-end) at (\b.center |- 0,0.23);
  \draw[arr,overlay] (helper-start)
    .. controls ($(helper-start)!0.18!(helper-end)+(0,-0.14)$)
    and ($(helper-start)!0.82!(helper-end)+(0,0.11)$)
    .. (helper-end);
 }
\foreach \a/\b/\dx in {pr1l/pr1/0pt,pbl/pb/0pt,psl/ps/0pt}
 {
  \coordinate (helper-start) at ([xshift=\dx]\a.north);
  \coordinate (helper-end) at (\b.center |- 0,-0.21);
  \draw[arr,overlay] (helper-start)
    .. controls ($(helper-start)!0.18!(helper-end)+(0,0.14)$)
    and ($(helper-start)!0.82!(helper-end)+(0,-0.11)$)
    .. (helper-end);
 }
\end{scope}
\end{tikzpicture}
\caption{Helper functions for collective (left) and point-to-point (right) commands.}
\label{fig:command-helpers}
\Description[Annotated examples showing which fields the helpers extract from a collective reduce and a point-to-point send.]{Two annotated commands show which helper returns which field.
A reduce call at the root illustrates a collective command, and a send illustrates a point-to-point command.
In both, name returns the command name, comm the communicator, and stream the stream.
For the reduce call, rank gives the executing rank, buff-src and buff-dst give the input and output buffers, and func gives the reduction operator.
For the send, rank-src and rank-dst give the source and destination ranks, and buff gives the buffer.}
\end{figure}
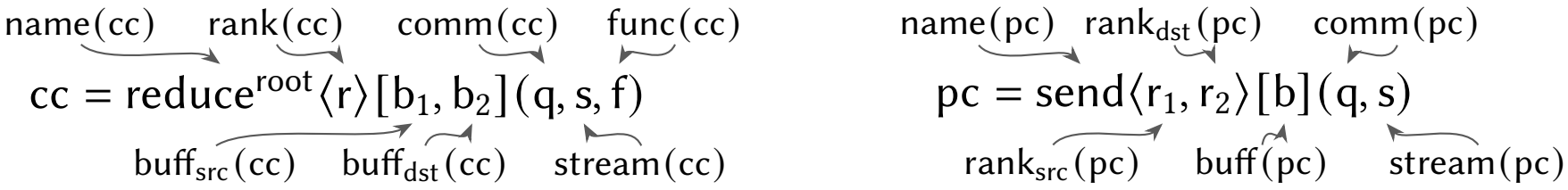
\endgroup

\paragraph{Commands and Programs}
A \emph{program} is a map from threads to commands.
A \emph{command}, $\cmd \in \Cmds$, is defined by the grammar below and includes the standard constructs of $\cskip$ (no-op) and sequential composition ($\cmd_1; \cmd_2$), as well as
\begin{enumerate*}
  \item $\sync(\gid\streamId)$, to \emph{synchronise} the current thread with stream $\streamId$, 
  \item \(\event(\gid\streamId,\eventId)\), to enqueue a new \emph{\cuda event} on stream \(\streamId\),
  \item \(\wait(\gid\streamId,\eventId)\), which \emph{blocks} the current thread until the given \cuda event is complete,
  \item a \emph{barrier}, that must be reached by all threads in a given set in order for any to proceed,
  \item a \emph{group} of commands,
  \item a \emph{basic command}, defined by the grammar \(\bcmd\),
  which is either a \emph{point-to-point command} (\(\pcmd\)) or a \emph{collective command} (\(\ccmd\)).
\end{enumerate*}

A point-to-point command is either a \emph{send} by some rank \(\rank_1\) to a peer \(\rank_2\) of some buffer \(\buffId\) local to \(\rank_1\),
or correspondingly a \emph{receive} by \(\rank_1\) from peer \(\rank_2\) into some buffer \(\buffId\) local to \(\rank_1\).
A collective command is one of eight standard routines:
broadcast, scatter, gather, reduce, all-to-all, all-gather, all-reduce or reduce-scatter.
The first four require a designated rank to act as the root for the routine,
so for each we distinguish between root and peer invocations of the command.

{
\[
\begin{array}{@{}r@{\;}c@{\;}r@{\;}c@{\;}l@{\qquad}r@{}}
\Cmds & \ni & \cmd & ::= &
\multicolumn{2}{@{}l@{}}{
  \cskip
  \mid \cmd_1;\cmd_2
  \mid \sync(\gid\streamId)
  \mid \event(\gid\streamId, \eventId)
  \mid \wait(\gid\streamId, \eventId)
  \mid \barrier(\threads)
  \mid \group{\cmd}
  \mid \bcmd
}
\\[3pt]
\BCmds & \ni & \bcmd & ::= &
\pcmd \mid \ccmd &
\PCmds \ni \pcmd ::=
  \ncclSend{\hlc{src}{\rank_1}}{\hlc{dst}{\rank_2}}{\hlc{src}{\buffId}}{\commId}{\streamId}
  \mid \ncclRecv{\hlc{dst}{\rank_1}}{\hlc{src}{\rank_2}}{\hlc{dst}{\buffId}}{\commId}{\streamId}
\\[3pt]
\CCmds & \ni & \ccmd & ::= &
\multicolumn{2}{@{}l@{}}{
  \begin{array}[t]{@{}l@{\quad}l@{}}
    \ncclBroadcastRoot{\hlc{src}{\rank}}{\hlc{src}{\buffId_1}}{\hlc{dst}{\buffId_2}}{\commId}{\streamId}
    & \mid \ncclBroadcastPeer{\hlc{dst}{\rank_1}}{\hlc{src}{\rank_2}}{\hlc{dst}{\buffId}}{\commId}{\streamId}
    \\
    \mid \ncclScatterRoot{\hlc{src}{\rank}}{\hlc{src}{\buffId_1}}{\hlc{dst}{\buffId_2}}{\commId}{\streamId}
    & \mid \ncclScatterPeer{\hlc{dst}{\rank_1}}{\hlc{src}{\rank_2}}{\hlc{dst}{\buffId}}{\commId}{\streamId}
    \\
    \mid \ncclGatherRoot{\hlc{dst}{\rank}}{\hlc{src}{\buffId_1}}{\hlc{dst}{\buffId_2}}{\commId}{\streamId}
    & \mid \ncclGatherPeer{\hlc{src}{\rank_1}}{\hlc{dst}{\rank_2}}{\hlc{src}{\buffId}}{\commId}{\streamId}
    \\
    \mid \ncclReduceRoot{\hlc{dst}{\rank}}{\hlc{src}{\buffId_1}}{\hlc{dst}{\buffId_2}}{\commId}{\streamId}{\reduceOp}
    & \mid \ncclReducePeer{\hlc{src}{\rank_1}}{\hlc{dst}{\rank_2}}{\hlc{src}{\buffId}}{\commId}{\streamId}{\reduceOp}
    \\
    \mid \ncclAllToAll{\hlc{src}{\rank}}{\hlc{src}{\buffId_1}}{\hlc{dst}{\buffId_2}}{\commId}{\streamId}
    & \mid \ncclAllGather{\hlc{src}{\rank}}{\hlc{src}{\buffId_1}}{\hlc{dst}{\buffId_2}}{\commId}{\streamId}
    \\
    \mid \ncclAllReduce{\hlc{src}{\rank}}{\hlc{src}{\buffId_1}}{\hlc{dst}{\buffId_2}}{\commId}{\streamId}{\reduceOp}
    & \mid \ncclReduceScatter{\hlc{src}{\rank}}{\hlc{src}{\buffId_1}}{\hlc{dst}{\buffId_2}}{\commId}{\streamId}{\reduceOp}
  \end{array}
}
\end{array}
\]
}

It is useful to note which ranks are senders or receivers, and which buffers are read or written to.
Therefore, ranks that send data and buffers which are read are highlighted in \textcolor{src}{red},
and ranks that receive data and buffers which are written to are highlighted in \textcolor{dst}{blue}.
We also note that the first rank to appear in a command is always the \emph{active} rank,
and all buffers are local to the active rank.
\paragraph{Subcommands and Elementary Commands}
We define the \emph{subcommands} of a command inductively by
{\(\subs{\cmd_1;\cmd_2} \defeq \set{\cmd_1;\cmd_2} \cup \subs{\cmd_1} \cup \subs{\cmd_2}\)},
and {\(\subs{\cmd} \defeq \set{\cmd}\)} otherwise;
thus every command is a subcommand of itself.
We call all those commands where \(\subs{\cmd} = \set{\cmd}\) \emph{elementary commands}.
Finally we define the \emph{elementary subcommands} of \(\cmd\) as all the subcommands of \(\cmd\) that are elementary: \(\elemsubs{\cmd} \defeq \set{\cmd' \st \cmd' \in \subs{\cmd}, \;\cmd' \text{ is elementary}}\).
\paragraph{Well-Formed Programs}
We assume that our programs are \emph{well-formed} in that all constituent group commands and barriers are well-formed.
A group command $\group{\cmd}$ is well-formed iff 
every elementary subcommand of \(\cmd\) is either a basic command or \(\cskip\): 
\(\forall \cmd'\!\in\elemsubs{\cmd}.\; \cmd'\!\in\BCmds\cup\set{\cskip}\).
A barrier call $\barrier(\threads)$ is \emph{well-formed} iff \(\threads \neq \emptyset\), and if the call is made by thread \(\thread\), then \(\thread \in \threads\).
Hereafter, we assume that all programs are well-formed and only consider well-formed programs in our formalism.
\paragraph{Communication Channels}
A \emph{(communication) channel} is used by P2P commands specifically;
it enforces a first-in-first-out order on relevant commands.
A command in a channel may either be \emph{ready} for matching or \emph{not ready},
depending on whether it is blocked by other commands that it shares a stream with.
The channel used by a P2P command is determined by the pair of ranks involved,
as well as the nature (send or receive) of the command.
Therefore, we define the set of \emph{channel identifiers} by \(\ChannelIds \defeq \Ranks^2 \times \set{\ncclCmdName{send}, \ncclCmdName{recv}}\),
and channels by \(\Channels \defeq \close{(\PCmds \times \EventIds \times \Bool)}\),
where $\Bool$
denotes the Boolean set. 
For instance,  an entry \((\pcmd, \eventId, \bot)\) on the channel indicates that command \(\pcmd\) is associated with \cuda event \(\eventId\) and
is \emph{not} ready for matching. %
\paragraph{Helpers}
\Cref{fig:command-helpers} summarises the various getter functions we use to project out the components of each command.
Their full definitions and examples are available in \cref{app:helpers}.

Note that the first rank is always the executing rank:
this means that for \(\ncclCmdName{recv}\),
\(\rank_1\) is instead the destination rank.
For peer (non-root) versions of collective commands,
the first rank is the active rank,
and the second rank is the root.
We also define an additional helper for point-to-point commands that returns the communication channel used --
this is identified by the triple of source and destination rank,
and whether the command itself is a send or receive:
\(\getChannel{\pcmd}\defeq(\getRankSrc{\pcmd},\getRankDst{\pcmd},\getType{\pcmd})\).
We lift relevant command helpers to operations as expected.
\paragraph{Operations}
Whereas a \emph{command} is a rank-local invocation for a particular collective (or P2P transfer),
an \emph{operation} represents a set of such calls that is sufficient to have an effect on memory.
In other words, operations are the natural lifting of commands from ranks to communicators.
We define P2P operations as \(\POps \ni \pop ::= \ncclSendRecvOp{\rank_1}{ \rank_2}{\buffId_1}{\buffId_2}{\gid\streamIds}\)
and collective operations as follows, where \(\gid\buffIds\subseteq\BuffIds\)
and \(\emptyset\ne\gid\streamIds\subseteq\StreamIds\).
The set of all operations is \(\Ops \defeq \POps\cup\COps\).
\[
\begin{array}{@{}r @{\hspace{2pt}} l@{}}
\COps \ni \cop ::= &
    \ncclBroadcastOp{\gid\buffId}{\gid\buffIds}{\gid\streamIds}
    \mid \ncclScatterOp{\gid\buffId}{\gid\buffIds}{\gid\streamIds}
    \mid \ncclGatherOp{\gid\buffIds}{\gid\buffId}{\gid\streamIds}
    \\ &
    \mid \ncclReduceOp{\gid\buffIds}{\gid\buffId}{\gid\streamIds}{\reduceOp}
    \mid \ncclAllToAllOp{\gid\buffIds_1}{\gid\buffIds_2}{\gid\streamIds}
    \mid \ncclAllGatherOp{\gid\buffIds_1}{\gid\buffIds_2}{\gid\streamIds}
    \\ &
    \mid \ncclAllReduceOp{\gid\buffIds_1}{\gid\buffIds_2}{\gid\streamIds}{\reduceOp}
    \mid \ncclReduceScatterOp{\gid\buffIds_1}{\gid\buffIds_2}{\gid\streamIds}{\reduceOp}
\end{array}
\]
\paragraph{Multisets}
Given a multiset $m$,  we write \(m(x)\) for the multiplicity of \(x\) in $m$; we write \(\mset{a,b,c,a}\) for the multiset containing two occurrences of \(a\) and one each of \(b\) and \(c\),
and \(\emptymset\) for the empty multiset.
We write \(m\uplus n\) for the additive union of $m$ and $n$ (where multiplicities are summed point-wise),
and write \(m\leq n\) when \(m(x)\leq n(x)\) for every \(x\).
\paragraph{Streams and Communicators}
In \cuda, a stream is a sequence of operations to be executed on the device.
Intuitively, work within a stream is ordered,
but distinct streams on the same device can progress independently,
unless explicitly synchronised.
As \nccl enforces explicit stream synchronisation around groups,
we model groups as adding distinct \emph{batches} of work to each stream used,
to enforce strict order between each group on each stream.
We treat an ungrouped communication command as if it was in a group containing just itself,
so a batch is also created on the relevant stream in this case.
For synchronisation, we annotate each batch with event and thread identifiers to track its originating group and issuing thread.
Therefore, a stream
\(\stream \in \Streams \subseteq \close{\left(
  (\EventIds\times\Threads\times\close{\BCmds})
  \cup \set{\event(\eventId)\st\eventId\in\EventIds}
\right)}\)
is a sequence of batches and \cuda events, with each batch of the form  \((\eventId,\thread,\cmds)\), where \(\thread\) is the thread that issued the batch and \(\cmds\) is a sequence of commands.
A batch corresponds to the commands from a group (or singleton command) that target that stream,
and batches derived from the same group shall have matching \(\eventId\) identifiers.
We assume the existence of a \emph{stream map} that,
given a rank and a stream index,
returns the stream corresponding to that index on that rank:
\(\streams \in \StreamIds \to \Streams\).
A communicator is a tuple comprising a set of participating ranks,
a pair of send and receive communication channels for each pair of ranks in the communicator,
a sequence of collective commands that are ready for matching,
and a multiset of pending entries \((\op,\eventIds)\):
\[
\begin{aligned}
\comm\in\Comms\subseteq{}&\mathcal{P}(\Ranks)\times(\ChannelIds\rightharpoonup\Channels)
 \times\close{(\CCmds\times\EventIds)}\times\mathcal{M}(\Ops\times\mathcal{P}(\EventIds))
\end{aligned}
\]
Given a communicator \(\comm\), we project the ranks by \(\comm.\ranks\),
the channel map by \(\comm.\channels\),
the commands by \(\comm.\ccmds\),
and the pending operations and associated group IDs by \(\comm.\ops\).
Additionally we write \(\comm.\pcmds \defeq \mset{(\pcmd, \eventId)\st \channelId \mapsto \pcmds_1\cdot(\pcmd,\eventId,\dontcare)\cdot\pcmds_2\in\comm.\channels}\) for the multiset of all elements of any channel.
We lift these projections to collections of communicators naturally,
\eg given a map of communicator IDs to communicators \(\comms \in \CommIds \rightarrow \Comms\),
we write \(\comms.\ranks\) for \(\textstyle\bigcup_\commId(\comms(\commId).\ranks)\).
For collective queues, we collect their elements as a set:
\(\comms.\ccmds \defeq \bigcup_{\commId\in\CommIds}\toSet(\comms(\commId).\ccmds)\).
For pending operations, we use multiset sum instead:
\(\comms.\ops \defeq \biguplus_{\commId\in\CommIds}\comms(\commId).\ops\).
\subsection{The \nccl Operational Semantics}
\label{sec:opsem-transitions}
\begin{figure}[tbp]
\footnotesize
\textbf{\;\;Program transitions:} $\Progs  \arrprog{\Labs \uplus \{\empL\} \!} \Progs$
\hfill
\textbf{\;\;Command transitions:} $\Cmds \arrcomm{\Labs \uplus \{\empL\}\!} \Cmds$
\;\;\\
\hrule
\hrule\vspace{-3pt}
\begin{mathpar}[\lineskip=0.7em plus 0.2em]
\inferrule*{
  \prog(\thread) \arrcomm{\lb} \cmd\\
  \lb \not\in \BarrierLabs
}
{
	\prog \arrprog{\lb} \upmap{\prog}{\thread}{\cmd}
}
\and
\inferrule*{
  \forall\thread\in \threads.\;\prog(\thread) \arrcomm{\barrier(\threads)} \cmd_\thread \\
  \prog' = \set{\thread \mapsto \cmd_\thread \st \thread \in \threads} \cup \set{\thread \mapsto \prog(\thread) \st \thread \not\in \threads}
}
{\prog\arrcomm{\empL}\prog'}
\and
\inferrule*{\cmd_1 \arrcomm{\lb} {\cmd}'_1}
{\cmd_1;\cmd_2 \arrcomm{\lb} {\cmd}'_1;\cmd_2}
\and
\inferrule*{ }
{\cskip;\cmd \arrcomm{\empL} \cmd}
\and
\inferrule*{ }
{\bcmd \arrcomm{\bcmd} \cskip}
\and
\inferrule*{ }
{\group{\cmd} \arrcomm{\groupCmd(\cmd)} \cskip}
\and
\inferrule*{ }
{\event(\streamId, \eventId) \arrcomm{\event(\streamId, \eventId)} \cskip}
\and
\inferrule*{ \eventId \text{ is fresh} }
{\sync(\streamId) \arrcomm{\event(\streamId, \eventId)} \wait(\streamId, \eventId)}
\and
\inferrule*{ }
{\wait(\streamId, \eventId) \arrcomm{\doneSync(\streamId, \eventId)} \cskip}
\and
\inferrule*{ }
{\barrier(\threads) \arrcomm{\barrier(\threads)} \cskip}
\end{mathpar}
\hrule\hrule\hrule
\begin{mathpar}[\lineskip=0.7em plus 0.2em]
\namedinferrule{
  \eventId\text{ is fresh}\\
  (\getRank{\ccmd}, \getStream{\ccmd}) = \streamId\\
  \streams' = \upmap{\streams}{\streamId}{(\eventId,\thread,\seq{\ccmd}) \cdot \streams(\streamId)}
}
{\mem,\streams,\comms \arrprog{\ccmd} \mem,\streams',\comms}
{enq-col}
\and
\namedinferrule{
  \eventId\text{ is fresh}\\
  (\getRank{\pcmd}, \getStream{\pcmd}) = \streamId\\
  \getComm{\pcmd} = \commId\\
  \streams' = \upmap{\streams}{\streamId}{(\eventId,\thread,\seq{\pcmd}) \cdot \streams(\streamId)}\\
  \comms(\commId) = (\ranks, \channels, \ccmds, \ops)\\
  \getChannel{\pcmd} = \channelId\\
  \channels(\channelId) = \channel\\
  \comms' = \upmap{\comms}{\commId}{(\ranks, \upmap{\channels}{\channelId}{(\pcmd, \eventId, \bot) \cdot \channel}, \ccmds, \ops)}
}
{\mem,\streams,\comms \arrprog{\pcmd} \mem,\streams',\comms'}
{enq-p2p}
\and
\namedinferrule{
  (\streams',\comms') = \enqueueGroup(\thread,\cmd,\streams,\comms)
}
{\mem,\streams,\comms\arrprog{\groupCmd(\cmd)} \mem,\streams',\comms'}
{enq-group}
\and
\namedinferrule{ \streams' = \upmap{\streams}{\streamId}{\event(\eventId) \cdot \streams(\streamId)} }
{\mem,\streams,\comms \arrprog{\event(\streamId, \eventId)} \mem,\streams',\comms}
{event-create}
\and
\namedinferrule{
  \streams(\streamId) = \stream \cdot \event(\eventId)\\
  \streams' = \upmap{\streams}{\streamId}{\stream}
}
{\mem,\streams,\comms \arrcomm{\empL} \mem,\streams',\comms}
{event-done}
\and
\namedinferrule{\event(\eventId) \not \in \streams(\streamId)}
{\mem,\streams,\comms \arrprog{\doneSync(\streamId, \eventId)} \mem,\streams,\comms}
{event-sync}
\and
\namedinferrule{
  \streams(\streamId) = \stream \cdot (\eventId,\thread, \cmds\cdot\pcmd)\\
  \commId = \getComm{\pcmd}\\
  \streams' = \upmap{\streams}{\streamId}{\stream\cdot(\eventId,\thread, \cmds)}\\
  (\ranks, \channels, \ccmds, \ops) = \comms(\commId)\\
  \getChannel{\pcmd} = \channelId\\
  \channels(\channelId) = \channel \cdot (\pcmd, \eventId, \bot) \cdot \channel'\\
  (\pcmd, \eventId, \bot) \not\in \channel'\\
  \channels' = \upmap{\channels}{\channelId}{\channel\cdot(\pcmd, \eventId, \top)\cdot\channel'}\\
  \comms' = \upmap{\comms}{\commId}{(\ranks, \channels', \ccmds, \ops)}
}
{\mem,\streams,\comms \arrcomm{\empL} \mem,\streams',\comms'}
{deq-p2p}
\and
\namedinferrule{
  \streams(\streamId) = \stream \cdot (\eventId,\thread, \cmds\cdot\ccmd)\\
  \commId = \getComm{\ccmd}\\
  \ranks' = \set{\getRank{\ccmd'} \st (\ccmd',\dontcare) \in \comms.\ccmds}\\
  \getRank{\ccmd} \not\in \ranks'\\
  \streams' = \upmap{\streams}{\streamId}{\stream\cdot(\eventId,\thread, \cmds)}\\
  (\ranks, \channels, \ccmds, \ops) = \comms(\commId)\\
  \comms' = \upmap{\comms}{\commId}{(\ranks, \channels, (\ccmd, \eventId)\cdot\ccmds, \ops)}
}
{\mem,\streams,\comms \arrcomm{\empL} \mem,\streams',\comms'}
{deq-col}
\and
\namedinferrule{
  (\ranks, \channels, \ccmds, \ops) = \comms(\commId)\\
  \channels(\rank_1,\rank_2,\ncclCmdName{send}) = \channel_1 \cdot (\pcmd_1, \eventId_1, \top)\\
  \channels(\rank_1,\rank_2,\ncclCmdName{recv}) = \channel_2 \cdot (\pcmd_2, \eventId_2, \top)\\
  (\op, \commId) = \mkSendRecv(\pcmd_1, \pcmd_2)\\
  \channels' = \upmap{\channels}{\rank_1,\rank_2,\ncclCmdName{send}}{\channel_1}\\
  \channels'' = \upmap{\channels'}{\rank_1,\rank_2,\ncclCmdName{recv}}{\channel_2}\\
  \comms' = \upmap{\comms}{\commId}{(\ranks, \channels'', \ccmds, \ops\uplus\mset{(\op,\set{\eventId_1,\eventId_2})})}
}
{\mem,\streams,\comms \arrcomm{\empL} \mem,\streams,\comms'}
{match-p2p}
\and
\namedinferrule{
  (\ranks, \channels, \ccmds'\cdot\ccmds, \ops) = \comms(\commId)\\
  (\op, \commId) = \mkCollective(\ranks, \set{\ccmd\st(\ccmd,\dontcare)\in\ccmds})\\
  \comms' = \upmap{\comms}{\commId}{(\ranks, \channels, \ccmds', \ops \uplus \mset{(\op,\set{\eventId\st (\dontcare,\eventId)\in\ccmds})})}
}
{\mem,\streams,\comms \arrcomm{\empL} \mem,\streams,\comms'}
{match-col}
\and
\namedinferrule{
  \comms(\commId) = (\ranks, \channels, \ccmds, \mset{(\op, \dontcare)} \uplus \ops)\\
  \mem' = \commit(\op, \mem)\\
  \comms' = \upmap{\comms}{\commId}{(\ranks, \channels, \ccmds, \ops)}
}{
  \mem,\streams,\comms \arrcomm{\empL} \mem',\streams,\comms'
}{commit}
\and
\namedinferrule{
  \streamIds = \set{\streamId \st (\eventId,\dontcare,\cmds) \in \stream, \streamId\mapsto\stream \in \streams} \neq \emptyset\\
  \forall\streamId\in\streamIds.\;
  \streams(\streamId) = \stream_\streamId \cdot (\eventId, \dontcare, \seq{})\\
  \forall(\dontcare, \eventIds)\in\comms.\ops.\; \eventId\not\in\eventIds\\
  \bcmds = \comms.\ccmds \cup \comms.\pcmds\\
  \forall(\bcmd, \eventId')\in\bcmds.\; \eventId \neq \eventId'\\
  \streams' = \set{\streamId\mapsto\stream_\streamId\st\streamId\in\streamIds}
  \cup \set{\streamId\mapsto\streams(\streamId)\st\streamId\not\in\streamIds}
}{
  \mem,\streams,\comms \arrcomm{\empL} \mem,\streams',\comms
}{continue}
\end{mathpar}
\hrule
\hrule\vspace{-10pt}
\caption{Above: program and command transitions; below: system transitions}\label{fig:channel-transitions}
\Description[Inference rules for program steps, command steps, and communication-system steps.]{Two blocks of inference rules describe execution.
The upper block shows how host threads advance through commands.
A barrier advances its participating threads together, and a stream synchronisation waits for an event.
The lower rules follow work through the system.
Calls enter their streams.
At issue time, a point-to-point call also joins a first-in-first-out channel for its ordered pair of ranks and call kind, send or receive, preserving issue order on that channel across streams.
Compatible calls match to form operations, and committing a matched operation updates memory.
Streams sharing an event advance once its work is complete.}
\end{figure}

We present the \nccl operational semantics in \cref{fig:channel-transitions} as a set of transition rules.
We first present the stronger semantics in which grouped point-to-point operations targeting the same peer execute in program order,
including across streams.
This interprets the ``order'' of the \hyperref[quote:p2p-ordering]{P2P ordering quotation} (\cref{sec:group-calls}) as program order.
Later (in \cref{sec:simplified-transitions}) we show which rules would need to change to model the alternative interpretation that such ordering is only per-stream.
\paragraph{Transition Labels}
We use labels to identify the transitions in the operational semantics  and to synchronise the transitions taken while processing the program (program transitions) with those taken by the rest of the system (comprising streams, communicators, and device memory).

We define barrier labels by
\(\BarrierLabs\ni\barrierLb\), where
$
 \BarrierLabs\defeq\set{\barrier(\threads)\st\emptyset\ne\threads\subseteq\Threads}
$.
We define synchronisation labels by
\(\SyncLabs\ni\syncLb\), where
$
\SyncLabs\defeq\{\event(\streamId, \eventId), \doneSync(\streamId,\eventId) \st \streamId \in \StreamIds, \allowbreak\eventId \in \EventIds\}.
$
Additionally, we allow commands to be used directly as labels.
A \emph{label}, \(\lb\in\Labs\), is a basic command, group label, synchronisation label, or barrier label:
$
 \Labs\defeq\BCmds\cup\set{\groupCmd(\cmd)\st\cmd\in\Cmds}\cup\SyncLabs\cup\BarrierLabs.
$
\paragraph{States, Transitions and Executions}
A \emph{state} \(\sysState\) is either a quadruple \((\prog,\mem,\streams,\comms)\) or the error state \(\badstate\) (to capture data races).
We write \(\sysState \trp \sysState'\) to denote a \emph{transition} from \(\sysState\) to \(\sysState'\).
Given a program \(\prog\), a communicator configuration that defines the set of ranks \(\ranks_\commId\) to participate in each communicator,
and an initial memory map \(\mem_0\in\Mems\) specifying the initial values for each buffer,
an \emph{error-free execution} is a sequence of states \(\sysState_0\trp\ldots\trp\sysState\) such that \(\sysState_0 = \left(\prog, \mem_0, \lambda\streamId.\seq{}, \comms_0\right)\),
and \(\sysState = \left(\lambda\thread.\cskip, \mem, \lambda\streamId.\seq{}, \comms_0\right)\) for some \(\mem\),
where \(\comms_0 = \textstyle\bigcup_{\commId\in\CommIds}\left[\commId \mapsto (\ranks_\commId,\lambda\channelId.\seq{},\seq{},\emptymset)\right]\).
An \emph{erroneous execution} is instead a sequence \(\sysState_0\trp\ldots\trp\badstate\).

We separate the \nccl program transitions (describing the steps in program execution) from its system transitions (that manipulate the streams, communicators and memory). 
The \nccl operational semantics is then defined by combining the transitions of its program and system components.
Program and system transitions carry an annotation of the form $\thread: \lb$, where $\thread$ denotes the executing thread and $\lb$ is either a label (in $\Labs$) or $\empL$ to denote a silent transition.
\paragraph{Program and Command Transitions}
The program transitions are described by the first two rules in \cref{fig:channel-transitions} (above), and are defined via \emph{command transitions} of their constituent threads (and their associated commands).
When a thread takes a non-barrier (command) transition, the first rule simply lifts it to the program. 
The second rule describes executing a barrier, where all threads participating in the barrier must simultaneously take a barrier step.
\paragraph{System Transitions}
The \nccl system transitions are defined in \cref{fig:channel-transitions} (below) as follows.
As we describe shortly,  we use several \emph{helper functions} (\eg $\enqueueGroup$) for clarity and ease of expression.
We present an intuitive description of them below and present them formally in \cref{subapp:transition_helpers}. 

\Cref{rule:enq-col} enqueues a collective command by assigning it a fresh ID, and adding it to the relevant stream as a unitary batch.
\Cref{rule:enq-p2p} enqueues a P2P command to a stream similarly, and 
further adds it to the relevant channel queue so that cross-stream ordering can be enforced.
\Cref{rule:enq-group} enqueues a group by adding a batch to each stream used by the group using the helper function \(\enqueueGroup\) (defined in \cref{subapp:transition_helpers}).
Given a thread $\thread$,
group body $\cmd$, a stream map $\streams$ and communicator map $\comms$, 
$\enqueueGroup(\thread,\cmd,\streams,\comms)$
returns a pair $(\streams', \comms')$ of the updated stream $\streams'$ and
communicator maps $\comms'$ by enqueuing the commands of the group.

\Cref{rule:event-create} creates the given event on the specified stream.
\Cref{rule:event-done} pops an event from a stream once it reaches the head.
\Cref{rule:event-sync} waits until the named event is no longer on the given stream.
When the foremost batch on a stream has a P2P command at its head,  \cref{rule:deq-p2p} pops it and marks the corresponding channel entry as ready.
Analogously, when the foremost batch on a stream has a collective command at its head, \cref{rule:deq-col} pops it to the collective matching queue on the relevant communicator.

When two channels in a communicator each have a matching send and receive, 
\cref{rule:match-p2p} pops them and adds a corresponding send-receive operation, constructed using the \(\mkSendRecv\) helper function (defined in \cref{subapp:transition_helpers}), to the communicator's pending operation pool.
Given a pair of send and receive (P2P) commands that agree on the ranks to participate and operate on the same communicator,
$\mkSendRecv$ returns the corresponding send/receive operation,
along with their communicator.
For instance,  when $\pcmd_1 = \ncclSend{\rank_1}{\rank_2}{\buffId_1}{\commId}{\streamId_1},$ and $\pcmd_2 =  \ncclRecv{\rank_2}{\rank_1}{\buffId_2}{\commId}{\streamId_2}$, then $\mkSendRecv(\pcmd_1, \pcmd_2) = (\ncclSendRecvOp{\rank_1}{\rank_2}{\buffId_1}{\buffId_2}{\gid\streamIds}, \commId)$.

Analogously, when there is a matching set of collectives at the head of a communicator's collective matching queue, \cref{rule:match-col} pops them and adds a corresponding collective operation, constructed using the \(\mkCollective\) helper function (defined in \cref{subapp:transition_helpers}), to the communicator's pending operation pool.
Given a set of ranks $\ranks$ and a \emph{matching} set $S$ of collective commands for each rank,
$\mkCollective(\ranks, S)$ returns the corresponding collective operation,
as well as the identifier of the communicator targeted by the operations.
For instance, given ranks $\ranks$ and $S =  \{ \ncclAllReduce{\rank}{\buffId_{1,\rank}}{\buffId_{2,\rank}}{\commId}{\streamId_\rank}{\reduceOp} \mid \rank \in \ranks \} $, then $\mkCollective(\ranks, S)$ returns $\big( \ncclAllReduceOp{\{ (\rank, \buffId_{1,\rank}) \mid \rank \in \ranks \}}{\{ (\rank, \buffId_{2,\rank}) \mid \rank \in \ranks \}}{\gid\streamIds}{\reduceOp} , \commId \big)$, with \(\gid\streamIds \defeq \set{(\rank,\streamId_\rank)\st\rank\in\ranks}\). 

\Cref{rule:commit} commits a pending operation to memory using the \(\commit \) helper function (defined in \cref{subapp:transition_helpers}), 
where $\commit(\op, \mem)$ returns the memory obtained from applying the effect of $\op$ to $\mem$. 
That is, for each $\gid\buffId$,
if $\gid\buffId \not\in \getBuffsDst{\op}$ then $\mem(\gid\buffId)$ remains unchanged;
otherwise, $\mem(\gid\buffId)$ is updated to $\evalOp(\op, \gid\buffId, \mem)$,
where $\evalOp(\op, \gid\buffId, \mem)$ determines the new contents to be written to \(\mem(\gid\buffId)\) after applying the effects of \(\op\),
and is as defined in \cref{subapp:transition_helpers}.
Finally,  once all work associated with a group is complete, \cref{rule:continue}
advances all relevant streams to their next batch.
\begin{figure}[tbp]
  \footnotesize
\centering
\begin{mathpar}
\inferrule*{
  \racy{\comms}
}
{\prog,\mem,\streams,\comms \trp{} \badstate}
\and
\inferrule*{
  \neg\racy{\comms}\\
  \prog \arrcomm{\empL} \prog'
}{
  \prog,\mem,\streams,\comms \trp \prog',\mem,\streams,\comms
}
\and
\inferrule*{
  \neg\racy{\comms}\\
  \mem,\streams,\comms \arrcomm{\empL} \mem',\streams',\comms'
}{
  \prog,\mem,\streams,\comms \trp \prog,\mem',\streams',\comms'
}
\and
\inferrule*{
  \neg\racy{\comms}\\
  \prog \arrprog{\lb} \prog'
  \\
  \mem,\streams,\comms \arrprog{\lb} \mem',\streams',\comms'
}{
  \prog,\mem,\streams,\comms \trp \prog',\mem',\streams',\comms'
}
\end{mathpar}
\hrule
\caption{\nccl operational semantics via its combined transitions}
\label{fig:combined-transitions}
\Description[Four inference rules showing how the program and communication system step together or independently.]{Four inference rules connect the program to the communication system.
A race leads to the error state.
Otherwise, either side can take a silent step on its own.
When both sides can take a step with the same label, they advance together.}
\end{figure}

\paragraph{Combined Transitions}
The \nccl operational semantics is defined by the combined transitions in \cref{fig:combined-transitions}.
The first rule describes the case where we encounter a \emph{data race}, whereupon we transition to the error state ($\badstate$). 
The notion of data race is captured by the $\racy \comms$ predicate in the premise, stating that there are distinct, pending operations that access the same buffer and at least one access is a write: $\racy \comms \defeq \lnot\disjointLocation(\ops)$ with $\ops = \mset{\op \st (\op, \dontcare)\in\comms.\ops}$, and where the helper function $\disjointLocation(\ops)$, defined in \cref{subapp:transition_helpers}, returns true iff no two distinct occurrences in $\ops$ target the same output buffer, and no occurrence has an input buffer used as an output buffer by another occurrence.
(Note that an individual occurrence may use the same buffer as both input and output;
in this case the operation is in-place.)

The next three rules describe non-racy transitions (captured by $\neg\racy{\comms}$ in their premise). 
The second (\resp third) rule describes the case where the program (\resp system) component takes a silent transition, and thus the system (\resp program) component is unchanged. 
The final rule describes the case where the program and system both take the \emph{same} transition (with the same label) and thus the transition combines their effects.
\subsection{Alternative, Weaker Reading of \nccl Semantics}
\label{sec:simplified-transitions}
\begin{figure}[bp]
\footnotesize
\hrule\hrule
\begin{mathpar}[\lineskip=0.7em plus 0.2em]
\namedinferrule{
  \eventId\text{ is fresh}\\
  (\getRank{\pcmd}, \getStream{\pcmd}) = \streamId\\
  \streams' = \upmap{\streams}{\streamId}{(\eventId,\thread,\seq{\pcmd}) \cdot \streams(\streamId)}\\
}
{\mem,\streams,\comms \arrprog{\pcmd} \mem,\streams',\comms}
{enq-p2p-w}
\and
\namedinferrule{
  \streams' = \enqueueGroupSimple(\thread,\cmd,\streams)
}
{\mem,\streams,\comms\arrprog{\groupCmd(\cmd)} \mem,\streams',\comms}
{enq-group-w}
\and
\namedinferrule{
  \streams(\streamId) = \stream \cdot (\eventId,\thread, \cmds\cdot\pcmd)\\
  \commId = \getComm{\pcmd}\\
  \streams' = \upmap{\streams}{\streamId}{\stream\cdot(\eventId,\thread, \cmds)}\\
  (\ranks, \pcmds, \ccmds, \ops) = \comms(\commId)\\
  \pcmds' = (\pcmd,\eventId) \cdot \pcmds\\
  \comms' = \upmap{\comms}{\commId}{(\ranks, \pcmds', \ccmds, \ops)}
}
{\mem,\streams,\comms \arrcomm{\empL} \mem,\streams',\comms'}
{deq-p2p-w}
\and
\namedinferrule{
  (\ranks, \pcmds, \ccmds, \ops) = \comms(\commId)\\
  \pcmds = \pcmds_1\cdot(\pcmd_1,\eventId_1)\cdot\pcmds_2\cdot(\pcmd_2,\eventId_2)\cdot\pcmds_3\\
  \forall(\pcmd,\dontcare)\in\pcmds_3.\; \getChannelSimple{\pcmd} \neq \getChannelSimple{\pcmd_2}\\
  \forall(\pcmd,\dontcare)\in\pcmds_2\cup\pcmds_3.\; \getChannelSimple{\pcmd} \neq \getChannelSimple{\pcmd_1}\\
  (\op, \commId) = \mkSendRecv(\pcmd_1, \pcmd_2)\\
  \comms' = \upmap{\comms}{\commId}{(\ranks, \pcmds_1\cdot\pcmds_2\cdot\pcmds_3, \ccmds, \ops\uplus\mset{(\op,\set{\eventId_1,\eventId_2})})}
}
{\mem,\streams,\comms \arrcomm{\empL} \mem,\streams,\comms'}
{match-p2p-w}
\end{mathpar}
\hrule
\hrule\vspace{-10pt}
\caption{Weakened system transitions}\label{fig:prog_transitions_simple}
\Description[Inference rules for the weaker ordering of point-to-point commands across streams.]{Four inference rules give the weaker semantics for point-to-point ordering.
A call enters its stream first and joins a shared communicator queue when it leaves the stream.
A send and receive can match only if each is the oldest pending call on its own channel.
These channels distinguish streams, allowing calls on different streams to match in a different order.}
\end{figure}

We present an alternative (weaker) semantics in which grouped point-to-point operations targeting the same peer execute in stream order,
without implied ordering across streams.
This interprets the ``order'' of the \hyperref[quote:p2p-ordering]{P2P ordering quotation} (\cref{sec:group-calls}) as stream order.

In this alternative semantics, we replace the system transitions \ref{rule:enq-p2p}, \ref{rule:enq-group}, \ref{rule:deq-p2p}, and \ref{rule:match-p2p} with their weaker variant shown in \cref{fig:prog_transitions_simple}. 
All other transitions are retained unchanged, except that \(\comms\) will be interpreted as \(\comms \in \CommIds \rightarrow \simple\Comms\) throughout, where $\simple\Comms$ is as defined in \cref{subapp:weak_transition_helpers}
and replaces per-channel P2P command sequences with a single sequence of all P2P that have reached the communicator.
In the definition of \(\comms_0\), we therefore replace \(\lambda\channelId.\seq{}\) with \(\seq{}\).

As with \ref{rule:enq-col}, \cref{rule:enq-p2p-w} simply adds a P2P command to the relevant stream;
unlike \cref{rule:enq-p2p},
there is no need to also add the command to a P2P channel.
\Cref{rule:enq-group-w} uses the weaker \(\simple\enqueueGroup\) helper instead, which only touches streams (and is defined in \cref{subapp:weak_transition_helpers}). 
When the head of the foremost batch on a stream is a P2P command, \ref{rule:deq-p2p-w} adds it to the relevant communicator's P2P matching queue.
Compared to \cref{rule:deq-p2p},
we do not need to enforce an ordering across streams by checking the per-channel FIFO.
Finally, \ref{rule:match-p2p-w} selects matching send/receive pairs out of a P2P matching queue to add a corresponding send-receive operation to the pending pool. Only the oldest send/receive using a given (weakened) P2P channel (includes stream) may be chosen for matching.
The $\getChannelSimple{.}$ helper function (defined in \cref{subapp:weak_transition_helpers}) in the premise is the weak counterpart of $\getChannel{.}$,
where we consider a channel to be per-stream rather than cross-stream.

\section{Litmus Tests}
\label{sec:litmus}
An integral part of the development of the operational semantics was the concurrent development of a suite of litmus tests.
These tests were necessary to describe \nccl more precisely than the existing documentation;
our iterative approach to designing tests and using them to refine the semantics is outlined in \cref{fig:empirical-process} of \cref{sec:ov-opsem}.
Each test targets a question about \nccl's semantics ---
thus, as the two were developed together, this does not constitute fully independent validation.
\subsection{Experimental Setup}
Our framework extends the work of \cite{correctness-nccl}.
The test configurations --
number of host threads and devices, initial buffers and communicator configurations --
are specified in YAML files,
which, alongside the litmus test itself, written in a DSL, are compiled to \cuda/\nccl and run inside our test harness.
A monitoring script written in Python dispatches the tests via SLURM~\cite{slurm} and monitors the cluster to ensure tests are run for the required number of iterations.
Each test is required to reach one million iterations
or iterate for one hour of wall time.
The results are then compared against an acceptable set of results,
derived from the semantics,
in order to highlight any contradictions with our model.
Tests used \nccl version 2.32.3 and \cuda 13.3.73,
and ran on two or three \nvidia A16 GPUs connected on a single node via PCIe.
\subsubsection*{AI Use}
GPT 6.1 Sol and 6 Astra were useful programming tools in supporting the development of the litmus testing framework.
\subsection{Test Suite Overview}
\label{sec:test-suite-overview}
As explained in \cref{sec:ov-opsem},
the tests were developed in an iterative cycle with the semantics.
The gaps in \nccl's documentation naturally lead to semantic questions:
by hypothesising an answer to the question,
we can formulate one or more litmus tests that should either support the hypothesis by producing results consistent with it,
or disprove it by producing results that would be impossible if the hypothesis were true.

For example, recall that in \cref{sec:command-matching} we asked whether reduce calls could match despite disagreeing on the reduce function to be used.
We hypothesised that reduce operators are \emph{not} required to match,
and that only the root reduce function is used.
Recall the litmus test in \cref{fig:reduce-operator-mismatch},
in \cref{sec:command-matching}.
This will either support that hypothesis by producing the sum
or falsify it by producing any other output, deadlocking or crashing.
We observed that the sum was always produced, so we failed to falsify our hypothesis with this test,
which \emph{supports} the hypothesis but does not prove it.

Now, consider a very similar test in \cref{fig:reduce-operator-mismatch-root1}, in which the roles of the two ranks are reversed.
Our hypothesis requires this to exhibit the same behaviour;
however, we instead observe that the reduce function of the \emph{non-root} rank is used.
This suggests that in fact the behaviour we observed was due to the reduce function on the lowest index rank taking priority,
which we suspect is undefined behaviour,
awaiting confirmation from \nvidia.
\begin{litmusfigure}
  \litmustest{
    \xbuff_1 \equiv \bufferArray{2}^N,\quad \xbuff_2 \equiv \bufferArray{3}^N
  }{
    \inarrIIs{
      \ncclReducePeer{\rank_1}{\rank_2}{\xbuff_1}{\commId_1}{\streamId_1}{\mathsf{product}}
    }{
      \ncclReduceRoot{\rank_2}{\xbuff_2}{\ybuff_2}{\commId_1}{\streamId_2}{\mathsf{sum}}
    }
  }
  \par\smallskip
  \(\ybuff_2\equiv\bufferArray{6}^N\) \accept
  \caption{When the root and peer are reversed, the root's reduce function no longer takes priority.}
  \label{fig:reduce-operator-mismatch-root1}
  \Description[Reduction litmus test with the root and peer swapped, showing that the peer's product can determine the result.]{This reduction litmus test swaps the root and peer from Figure 3.
  Rank 1 supplies twos and requests a product.
  Rank 2, now the root, supplies threes and requests a sum.
  Six in every element of the root's output is allowed, so the peer's product can determine the result.}
\end{litmusfigure}

This approach means that the suite is organised around families of semantic questions.
\Cref{fig:litmus-overview} gives an overview of these categories,
the type of questions we asked for each,
and the number of tests.
Results are summarised in \cref{fig:campaign-outcomes}.
\begin{figure}[tbp]
\centering
\small
\Description[Two tables summarising the 147 litmus tests by question and by observed outcome.]{Two tables describe the same 147 litmus tests.
The upper table groups them by the question tested, and the lower table groups them by the outcome observed.}
\begin{subfigure}{\linewidth}
\phantomsubcaption\label{fig:litmus-overview}
\renewcommand{\arraystretch}{1.12}
\begin{tabular}{@{}>{\raggedright\arraybackslash}p{0.35\linewidth}
                  >{\raggedright\arraybackslash}p{\dimexpr0.55\linewidth-4\tabcolsep\relax}
                  >{\raggedleft\arraybackslash}p{0.10\linewidth}@{}}
\toprule
Concept tested & Questions of the form... & \# Tests \\
\midrule
Command matching &
Which calls can form one operation? & 43 \\[3pt]
Grouping and host ownership &
When can one thread’s calls progress together? & 23 \\[3pt]
P2P ordering &
Which send matches which receive? & 22 \\[3pt]
Dependencies and synchronisation &
When can a later operation safely consume a result? & 23 \\[3pt]
Communicator interaction &
How do operations interact between communicators? & 13 \\[3pt]
Buffer aliasing &
When do accesses conflict? & 10 \\[3pt]
Collective values &
How are contributions combined and distributed? & 13 \\[3pt]
\midrule
Total & & \NumLitmusTests{} \\
\bottomrule
\end{tabular}
\Description[Table of seven test categories, with a representative question and test count for each.]{Table A gives the test count and a representative question for each of seven categories.
Command matching, 43 tests. Which calls can form one operation?
Grouping and host ownership, 23 tests. When can one thread's calls progress together?
Point-to-point ordering, 22 tests. Which send matches which receive?
Dependencies and synchronisation, 23 tests. When can a later operation safely consume a result?
Communicator interaction, 13 tests. How do operations interact between communicators?
Buffer aliasing, 10 tests. When do accesses conflict?
Collective values, 13 tests. How are contributions combined and distributed?}
\end{subfigure}
\par\medskip
\begin{subfigure}{\linewidth}
\phantomsubcaption\label{fig:campaign-outcomes}
\renewcommand{\arraystretch}{1}
\begin{tabular}{@{}>{\raggedright\arraybackslash}p{0.82\linewidth}
                  >{\raggedleft\arraybackslash}p{\dimexpr0.18\linewidth-2\tabcolsep\relax}@{}}
\toprule
Recorded outcome & \# Tests \\
\midrule
Completed with results consistent with expectations (non-UB) & 90 \\
Expected UB, observed consistent results & 24 \\
Expected UB, observed corruption of output buffers & 9 \\
Expected UB/deadlock, terminated abnormally & 24 \\
\midrule
Total & \NumLitmusTests{} \\
\bottomrule
\end{tabular}
\Description[Table of test counts for four observed outcomes, including buffer corruption and abnormal termination.]{Table B counts tests in four outcome categories.
90 tests where undefined behaviour was not expected completed with results consistent with expectations.
24 tests with expected undefined behaviour had consistent results.
9 tests with expected undefined behaviour showed corruption of output buffers.
24 tests with expected undefined behaviour or deadlock terminated abnormally.}
\end{subfigure}
\caption{(\subref{fig:litmus-overview}) above: overview of the litmus test suite; (\subref{fig:campaign-outcomes}) below: categorised test results.}
\label{fig:litmus-suite}
\end{figure}
\subsection{Selected Findings}
\paragraph{Independent progress within groups}
Recall the exchange example of \cref{fig:grouped-exchange},
discussed in \cref{sec:group-calls}.
This test is part of the grouping category in \cref{fig:litmus-overview},
and asks whether grouped point-to-point commands match in order,
similarly to grouped collectives.
The send/receive exchange shown in \cref{fig:grouped-exchange} illustrates how a small test can rule out a reasonable but incorrect interpretation of \nccl's behaviour.
Each rank issues a send before receiving from the other,
with both calls enclosed in a group.
If all calls targeting the same peer had to complete in program order,
neither send could complete,
because the corresponding receive would be waiting behind the other send.
The observed exchange instead supports an interpretation in which sends and receives progress independently.
Ordering applies to pairs of sends and pairs of receives,
but not between the two,
and indeed this is crucial for standard communication patterns.
\paragraph{Cross-stream ordering}
Recall our proposal in \cref{sec:group-calls} to clarify ordering for grouped P2P commands.
\Cref{fig:pairing} shows another test probing point-to-point call ordering,
which asks:
when otherwise identical sends that use different streams are grouped,
may they match in reverse order?
Distinct initial values allow us to identify which send matches each receive:
if they are paired in source order,
we will observe \(\xbuff_2\equiv\bufferArray{1}^N\) and \(\ybuff_2\equiv\bufferArray{2}^N\);
whereas if they are paired in reverse order,
we will have \(\xbuff_2\equiv\bufferArray{2}^N\) and \(\ybuff_2\equiv\bufferArray{1}^N\).
We only observed in-order matching in our experiments,
and analysis of \nccl source code confirms that reverse order is impossible.

\begin{figure}[htbp]
\centering\small
\litmustest{\xbuff_1\equiv\bufferArray{1}^N,\quad \ybuff_1\equiv\bufferArray{2}^N}{
\inarrIIs{
 \groupCmd\{\ncclSend{\rank_1}{\rank_2}{\xbuff_1}{\commId_1}{\streamId_1};\\
 \phantom{\groupCmd\{}\ncclSend{\rank_1}{\rank_2}{\ybuff_1}{\commId_1}{\streamId_2}\}
}{
 \ncclRecv{\rank_2}{\rank_1}{\xbuff_2}{\commId_1}{\streamId_3};\\
 \ncclRecv{\rank_2}{\rank_1}{\ybuff_2}{\commId_1}{\streamId_3}
}}
\par\addvspace{\smallskipamount}
$\xbuff_1\equiv \xbuff_2\;\land\;
 \ybuff_1\equiv \ybuff_2$\;\accept
\caption{It is left ambiguous by the documentation whether the two sends may be reversed; we only observed them being matched in order.}
\label{fig:pairing}
\Description[Litmus test of whether two grouped sends on different streams can match receives in reverse order.]{In this litmus test of cross-stream ordering, rank 1 groups two sends to rank 2, sending ones and then twos on different streams.
Rank 2 posts two receives on the same stream.
The figure marks receiving ones first and twos second as allowed.
This was the only order observed.}
\end{figure}
However, it remains unclear whether this is an intended feature of the library's contract with the user,
or an implementation detail.
We have asked \nvidia to clarify this,
and they engaged on the issue.
However, as we do not yet have a definitive response,
we have modelled both options in alternative versions of our semantics.
\Cref{sec:opsem-transitions} admits only in-order pairing for this case (therefore the annotated outcome is not just allowed, but required).
\Cref{sec:simplified-transitions} admits both orders,
so \cref{fig:pairing} would gain the additional outcome \(\xbuff_1\equiv\ybuff_2 \land \ybuff_1\equiv\xbuff_2\) \accept.
\paragraph{Synchronisation at group boundaries}
Now considering tests targeting synchronisation,
we want to know:
when can work on one stream rely on work enqueued to a different stream to be complete?
Groups provide some implicit stream synchronisation,
in addition to independent progress between contained calls.
\Cref{fig:group-boundaries} tests whether a group synchronises participating streams upon completion.
Each rank groups two independent reductions on separate streams,
then issues a third reduction that consumes the first’s output on the second’s stream.
This dependency requires the group’s implicit synchronisation.
All observed outcomes were consistent with this guarantee.
\begin{litmusfigure}
\begin{subfigure}{\linewidth}
\centering
\phantomsubcaption\label{fig:group-boundaries}
\litmustest{
\begin{gathered}
\xbuff_1\equiv\bufferArray{1}^N,\quad \ybuff_1\equiv\bufferArray{2}^N,\quad
\xbuff_2\equiv\bufferArray{3}^N,\quad \ybuff_2\equiv\bufferArray{4}^N\\
\end{gathered}
}{\inarrIIs{\groupCmd\{\\
\quad\ncclAllReduce{\rank_1}{\xbuff_1}{\ubuff_1}{\commId_1}{\streamId_1}{\mathsf{sum}};\\
\quad\ncclAllReduce{\rank_1}{\ybuff_1}{\vbuff_1}{\commId_1}{\streamId_2}{\mathsf{sum}}\\
\};\\
\ncclAllReduce{\rank_1}{\ubuff_1}{\wbuff_1}{\commId_1}{\streamId_2}{\mathsf{sum}}}{\groupCmd\{\\
\quad\ncclAllReduce{\rank_2}{\xbuff_2}{\ubuff_2}{\commId_1}{\streamId_3}{\mathsf{sum}};\\
\quad\ncclAllReduce{\rank_2}{\ybuff_2}{\vbuff_2}{\commId_1}{\streamId_4}{\mathsf{sum}}\\
\};\\
\ncclAllReduce{\rank_2}{\ubuff_2}{\wbuff_2}{\commId_1}{\streamId_4}{\mathsf{sum}}}}
\par\smallskip
$\begin{gathered}
\ubuff_1\equiv \ubuff_2\equiv\bufferArray{1+3}^N,\quad
\vbuff_1\equiv \vbuff_2\equiv\bufferArray{2+4}^N\\
\wbuff_1\equiv \wbuff_2\equiv\bufferArray{(1+3)+(1+3)}^N
\end{gathered}$\;\demand
\end{subfigure}
\par\medskip
\begin{subfigure}{\linewidth}
\centering
\phantomsubcaption\label{fig:forwarding}
\litmustest{\xbuff_1\equiv\bufferArray{1}^N}{
\inarrIII{
\ncclSend{\rank_1}{\rank_2}{\xbuff_1}{\commId_1}{\streamId_1}
}{
\ncclRecv{\rank_2}{\rank_1}{\xbuff_2}{\commId_1}{\streamId_2};\\
\sync(\rank_2,\streamId_2);\\
\ncclSend{\rank_2}{\rank_3}{\xbuff_2}{\commId_1}{\streamId_3}
}{
\ncclRecv{\rank_3}{\rank_2}{\xbuff_3}{\commId_1}{\streamId_4}
}}
\par\smallskip
$\xbuff_1\equiv \xbuff_2\equiv \xbuff_3\equiv\bufferArray{1}^N$\;\demand
\end{subfigure}
\caption{(\subref{fig:group-boundaries}) above: implicit synchronisation on group exit;
(\subref{fig:forwarding}) below: forwarding on different streams with explicit sync.}
\label{fig:synchronisation-tests}
\Description[Two litmus tests showing how data passes between streams using group synchronisation or an explicit wait.]{Two litmus tests show how a stream can use data produced on another stream.
The upper test relies on synchronisation at group exit.
Two grouped all-reduces produce four and six.
A third all-reduce on the second stream reads the first stream's result from both ranks and must produce eight.
The lower test uses explicit synchronisation.
Rank 2 receives ones from rank 1, synchronises the receiving stream, then forwards that buffer on another stream.
Rank 3 must receive ones.}
\end{litmusfigure}
\paragraph{Explicit synchronisation for point-to-point forwarding}
By comparison, consider \cref{fig:forwarding},
where explicit stream synchronisation is required to ensure the result of the first receive is passed on.
Without this synchronisation,
it is only guaranteed that the receive by thread 2 is \emph{issued} before the later send by that thread.
To ensure their \emph{execution} is ordered,
and to avoid a race,
it is necessary to add in a call to synchronise with the relevant stream,
as shown.
\subsection{Limitations}
Our observations cover at most three \nvidia A16 GPUs on one node connected via PCIe,
and do not establish whether the same behaviours occur on other architectures, across nodes, or with NVLink.
Access to further platforms and the cost of renting them limited our hardware coverage.
As a representative cost estimate,
a one-day AWS Capacity Block reservation for eight Blackwell B200 GPUs costs approximately US\$2,700 at time of writing (November 2026);
that is the minimum number of GPUs and length of reservation required by AWS~\cite{aws-capacity-blocks-pricing,aws-capacity-blocks-duration}.
Broader hardware testing remains necessary to assess how well our observations generalise.
However, we have reasonable confidence in our results due to agreement with the documentation and discussion with \nvidia engineers,
except where we have explicitly noted outstanding ambiguities.
\subsection{Contributions to \nccl Tests}
\label{sec:contrib-tests}
\nccl Tests~\cite{nccl-tests} is \nvidia's official test suite for \nccl correctness and performance,
although it is primarily focused on the latter.
Our test suite covers several areas of \nccl's behaviour not covered by the \nccl Tests suite,
such as command matching when threads have non-uniform ownership of ranks,
tests that rely on the implicit synchronisation guarantees of groups,
and observations of reliable ordering for point-to-point commands targeting the same peer,
even within a group.
Furthermore, since each test is explicitly associated with a set of correct outcomes provided by our semantics (acting as an oracle),
they naturally test conformance of any implementation or hardware configuration to \nccl's semantics.
We have therefore submitted a proposal to adapt our litmus tests for \nvidia's framework in order to enhance its coverage
from a correctness standpoint~\cite{nccl-tests-proposal}.

\section{Related Work}
\label{sec:related}
\paragraph{Litmus testing for GPU semantics}
Litmus testing has long been used to validate models of CPU weak memory~\cite{litmus-tool,herding-cats,Collier92}.
It was first applied to GPUs in a large testing campaign showing that NVIDIA and AMD devices exhibit weak memory behaviours, and yielding a model consistent with the observations~\cite{gpu-concurrency}.
Later work used stress testing to expose weak-memory bugs in CUDA applications~\cite{exposing-weak-memory-errors}, studied how to tune such tests~\cite{foundations-of-empirical-memory-consistency-testing},
and ran litmus tests over a diverse set of GPUs, including low-end mobile GPUs, as a basis for WebGPU conformance tests~\cite{mc-mutants,gpuharbor};
our litmus tests are similarly leading to contributions to the NCCL test suite.
Beyond memory models, litmus testing has been used to study inter-workgroup forward progress~\cite{workgroup-progress-models} and subgroup execution~\cite{simt-step} on GPUs.
Our framework and campaign follow this tradition, but our tests target the observable behaviour of a library API, not that of a language or instruction set.
\paragraph{Formal semantics of GPU programming models}
Much work has given operational semantics to GPU programming models at the thread and subgroup level.
Habermaier and Knapp formalised SIMT execution and proved it correct with respect to an interleaving semantics~\cite{simt-semantics}.
GPUVerify~\cite{gpuverify-journal} uses a lock-step semantics, proven equivalent to an interleaving one~\cite{interleaving-and-lock-step}, to check CUDA and OpenCL kernels without fine-grained concurrency for data races and barrier divergence.
Recent work proposes a thread-level semantics for the WebGPU shading language~\cite{wgsl-uniformity} and a flexible semantics for subgroup operations~\cite{simt-step}.
Program logics have also been proposed with support for reasoning about functional correctness of GPU programs~\cite{vercors-gpu,hoare-logic-gpus}.
All of this work concerns a single kernel on a single device, whereas we focus on inter-device communication.

GPU memory models have also been formalised~\cite{hower-hrf,hrf-relaxed,ptx-memory-model,overhauling-sc-atomics},
and verification tools built on top of them~\cite{gpumc,toward-unified-analysis-of-gpu-consistency}.
Several of these models include inter-device scopes, such as PTX's \emph{system} scope and OpenCL's \emph{all devices} scope, which order accesses to memory shared between devices.
However, our work is essentially orthogonal.
We give precise semantics to previously underspecified features of NCCL, such as the matching of operations across group calls.
Because the NCCL API is coarse-grained, and overlapping unsynchronised accesses to buffers are undefined behaviour, weak memory effects play no role in our semantics.
\paragraph{Collective communication libraries}
Parts of \mpi have been formalised,
including a TLA+ specification of a large subset of the standard~\cite{mpi-formal-spec},
and ISP~\cite{isp} uses MPI's ordering semantics to explore application executions systematically.
However, our work shows that \nccl's semantics differs substantially from \mpi due to the use of streams and command groups.

Prior work on \nccl examines its choice of kernels and network topologies in order to characterise its performance~\cite{demystifying},
while our work characterises the behavioural contract of the library.
Our semantics is also relevant to libraries with \nccl-compatible interfaces,
such as AMD's RCCL~\cite{rccl,rccl-compatibility} and Microsoft's MSCCL++~\cite{mscclpp}.
HiCCL~\cite{hiccl} separates communication logic from network-specific optimisations for portability.
On \nvidia hardware it uses \nccl point-to-point operations,
so our matching and ordering rules apply to its routines.
DFCCL~\cite{dfccl} uses preemption and decentralised scheduling to enable progress where \nccl would deadlock,
while we characterise \nccl's matching rules,
supporting reasoning about deadlock-avoidance.

\section{Future Work}
\label{sec:conclusion}
We would like to extend our testing to other GPU architectures,
interconnects, and multi-node configurations.
We would also investigate whether our matching, ordering and synchronisation rules generalise to other collective communication libraries,
particularly RCCL and MSCCL++,
as these expose \nccl-compliant interfaces.
This could lead to a generalised semantics,
or to clearer documentation of where the libraries differ or are incompatible;
either would support efforts to port programs between GPU vendor architectures.
Our semantics also provides a starting point for developing automated tools to check communication programs for deadlocks and buffer races.

\clearpage
\section*{Data-Availability Statement}
We make our litmus testing framework and the associated suite available as open source.
All associated files along with test run results are available at
\url{https://github.com/maxstu/nccl-litmus-testing}.
\printbibliography
\clearpage
\appendix
\section{Helper Functions}
\label{app:helpers}
We define the following helper functions,
where \(\pcmd \in \PCmds\), \(\ccmd \in \CCmds\) and \(\mathsf{c} \in \PCmds \cup \CCmds\):
\begin{itemize}
  \item \(\getType{c}\):   given a parameterised command, returns the name of the command without any parameters. \eg \(\getType{\ncclAllReduce{\rank}{\buffId_1}{\buffId_2}{\commId}{\streamId}{\reduceOp}} = \ncclCmdName{allReduce}\)
  \item \(\getRank{\bcmd}\): given a basic command, returns the rank that will execute the command.\\
        \eg \(\getRank{\ncclAllReduce{\rank}{\buffId_1}{\buffId_2}{\commId}{\streamId}{\reduceOp}} = \rank\),
        and \(\getRank{\ncclBroadcastPeer{\rank_1}{\rank_2}{\buffId}{\commId}{\streamId}} = \rank_1\).
  \item \(\getComm{\cmd}\): given a command, returns the communicator identifier it targets.\\
        \eg \(\getComm{\ncclAllReduce{\rank}{\buffId_1}{\buffId_2}{\commId}{\streamId}{\reduceOp}} = \commId\).
  \item \(\getStream{\cmd}\): given a command, returns the stream identifier it targets.\\
        \eg \(\getStream{\ncclAllReduce{\rank}{\buffId_1}{\buffId_2}{\commId}{\streamId}{\reduceOp}} = \streamId\).
  \item \(\getRankSrc{\pcmd}\): given a P2P command, returns the source rank.\\
        \eg \(\getRankSrc{\ncclSend{\rank_1}{\rank_2}{\buffId}{\commId}{\streamId}} = \rank_1\),
        and \(\getRankSrc{\ncclRecv{\rank_1}{\rank_2}{\buffId}{\commId}{\streamId}} = \rank_2\).
  \item \(\getRankDst{\pcmd}\): given a P2P command, returns the destination rank.\\
        \eg \(\getRankDst{\ncclSend{\rank_1}{\rank_2}{\buffId}{\commId}{\streamId}} = \rank_2\),
        and \(\getRankDst{\ncclRecv{\rank_1}{\rank_2}{\buffId}{\commId}{\streamId}} = \rank_1\).
  \item \(\getBuff{\pcmd}\): given a P2P command, returns the buffer being transferred.\\
        \eg \(\getBuff{\ncclSend{\rank_1}{\rank_2}{\buffId}{\commId}{\streamId}} = (\rank_1,\buffId)\),
        and \(\getBuff{\ncclRecv{\rank_1}{\rank_2}{\buffId}{\commId}{\streamId}} = (\rank_1,\buffId)\).
  \item \(\getChannel{\pcmd}\): given a P2P command, returns the communication channel.\\ \(\getChannel{\pcmd} \defeq (\getRankSrc{\pcmd}, \getRankDst{\pcmd}, \getType{\pcmd})\).
  \item \(\getBuffSrc{\ccmd}\): given a collective command, returns the input buffer.\\
        \eg \(\getBuffSrc{\ncclAllReduce{\rank}{\buffId_1}{\buffId_2}{\commId}{\streamId}{\reduceOp}} = (\rank,\buffId_1)\).
  \item \(\getBuffDst{\ccmd}\): given a collective command, returns the output buffer.\\
        \eg \(\getBuffDst{\ncclAllReduce{\rank}{\buffId_1}{\buffId_2}{\commId}{\streamId}{\reduceOp}} = (\rank,\buffId_2)\).
  \item \(\getOp{\ccmd}\): given a collective command which involves a reduce, returns the reduce operation.
        \eg \(\getOp{\ncclAllReduce{\rank}{\buffId_1}{\buffId_2}{\commId}{\streamId}{\reduceOp}} = \reduceOp\).
\end{itemize}
\subsection{Transition Helpers}
\label{subapp:transition_helpers}
\paragraph{The \(\groupToStream\) and  \(\groupToChannel\) functions}
Given a group body {\(\cmd\)}, an event identifier \(\eventId\), a stream identifier \(\streamId\), a communicator identifier \(\commId\) and a channel triple \(\channelId\),
\(\groupToStream(\cmd, \streamId)\) returns a sequence of the elementary subcommands of \(\cmd\) targeting \(\streamId\) in sequential order, and $\groupToChannel(\cmd, \eventId, \commId, \channelId)$ returns a sequence of the elementary subcommands of \(\cmd\) that target \(\commId\) and use \(\channelId\), in sequential order.
\begin{align*}
  \groupToStream &: \Cmds \times \StreamIds \rightarrow \close{\Cmds}\\
  \groupToStream(\cskip,\streamId) &= \seq{}\\
  \groupToStream(\bcmd,\streamId) &=
                                    \begin{cases}
                                      \seq{\bcmd} & \text{if }(\getRank{\bcmd},\getStream{\bcmd})=\streamId\\
                                      \seq{} & \text{otherwise}
                                    \end{cases}\\
  \groupToStream(\cmd_1;\cmd_2,\streamId) &=
                                            \groupToStream(\cmd_2,\streamId)\cdot\groupToStream(\cmd_1,\streamId)
\end{align*}
\begin{align*}
  \groupToChannel &:
  \Cmds \times \EventIds \times \CommIds \times \ChannelIds
                    \rightharpoonup \Channels\\
  \groupToChannel(\cskip,\eventId,\commId,\channelId) &= \seq{}\\
  \groupToChannel(\bcmd,\eventId,\commId,\channelId) &=
                                    \begin{cases}
                                      \seq{(\bcmd,\eventId,\bot)} & \text{if } \bcmd\in\PCmds\land\getComm{\bcmd}=\commId\\
                                      & \phantom{\text{if }}\mathord{\land}\:\getChannel{\bcmd}=\channelId\\
                                      \seq{} & \text{otherwise}
                                    \end{cases}\\
  \groupToChannel(\cmd_1;\cmd_2,\eventId,\commId,\channelId) &=
                                            \groupToChannel(\cmd_2,\eventId,\commId,\channelId)\cdot\groupToChannel(\cmd_1,\eventId,\commId,\channelId)
\end{align*}
\paragraph{\(\enqueueGroup\):} is a function that, given a thread identifier,
a (well-formed) group body, a stream map and a communicator map, returns updated stream and
communicator maps in which the commands of the group have been enqueued.
\begin{align*}
  &\enqueueGroup(\thread,\cmd,\streams,\comms)=(\streams_1\cup\streams_2,\comms'\cup\comms'')\\
  & \qquad\text{where }
    \begin{aligned}[t]
      \eventId &\text{ is fresh }\\
      \streamIds &= \set{(\getRank{\bcmd},\getStream{\bcmd})\st \bcmd\in\elemsubs{\cmd}\cap\BCmds}\\
      \streams_1 &= \textstyle\bigcup_{\streamId\in\streamIds} [\streamId\mapsto(\eventId, \thread, \groupToStream(\cmd,\streamId))\cdot\streams(\streamId)] \\
      \streams_2 &= \textstyle\bigcup_{\streamId\not\in\streamIds}[\streamId\mapsto\streams(\streamId)]\\
      \commIds &= \set{\getComm{\bcmd} \st \bcmd \in \elemsubs{\cmd}\cap\BCmds}\\
      \comms' &=
                \textstyle\bigcup_{\commId\in\commIds}
        \left[\begin{aligned}
          &\commId \mapsto (\ranks_\commId,\channels'_\commId,\ccmds_\commId,\ops_\commId)\\
        \end{aligned}\right]\\
               &\qquad\text{where }
                 \begin{aligned}[t]
                   \comms(\commId) &= (\ranks_\commId,\channels_\commId,\ccmds_\commId,\ops_\commId)\\
                   \channels'_\commId &= \left[
                   \channelId\mapsto
                   \groupToChannel(\cmd,\eventId,\commId,\channelId)\cdot\channels_\commId(\channelId)
                   \right]
                 \end{aligned}\\
      \comms'' &= \textstyle\bigcup_{\commId\in\CommIds\setminus\commIds}
                 [\commId\mapsto\comms(\commId)]
    \end{aligned}
\end{align*}
\paragraph{\(\disjointLocation : \mathcal{M}(\Ops) \to \textsf{Prop}\):} given a multiset of operations,
returns true if and only if no two distinct occurrences target the same output buffer,
and no occurrence has an input buffer used as an output buffer by another occurrence.
\[ 
  \begin{aligned}
  \disjointLocation &: \mathcal{M}(\Ops) \to \textsf{Prop} \\
  \disjointLocation(\ops) &\defeq \forall\op_1,\op_2\in\Ops.\;
  \mset{\op_1,\op_2}\leq\ops \implies\\
  &\left(
    \begin{aligned}
      &\getBuffsDst{\op_1} \cap \getBuffsDst{\op_2} = \emptyset\\
      & \land \getBuffsDst{\op_1} \cap \getBuffsSrc{\op_2} = \emptyset
    \end{aligned}
  \right)
  \end{aligned}
\]
Note that when \(\op_1=\op_2\), the premise requires at least two occurrences of that operation,
so equal operation values do not exempt distinct occurrences from the conflict check.
\paragraph{\(\mkSendRecv : \PCmds^2 \rightharpoonup \POps \times \CommIds\):} a partial function from  pairs of P2P commands to pairs of P2P operations and communicators.
Intuitively, given a send and receive command that agree on the ranks to participate and operate on the same communicator,
it returns the corresponding send/receive operation,
as well as the communicator.
For all other cases where the send and receive do not match,
or the two commands are not one send and one receive,
the function is undefined.
In the following, \(\gid\streamIds \defeq \set{(\rank_1,\streamId_1),(\rank_2,\streamId_2)}\):
\begin{align*}
\mkSendRecv  
&:
\PCmds^2 \rightharpoonup \POps \times \CommIds \\
  \mkSendRecv(
  \ncclSend{\rank_1}{\rank_2}{\buffId_1}{\commId}{\streamId_1},
  \ncclRecv{\rank_2}{\rank_1}{\buffId_2}{\commId}{\streamId_2})
  &=
  (\ncclSendRecvOp{\rank_1}{\rank_2}{\buffId_1}{\buffId_2}{\gid\streamIds}, \commId)\\
  \mkSendRecv(
  \ncclRecv{\rank_2}{\rank_1}{\buffId_2}{\commId}{\streamId_2},
  \ncclSend{\rank_1}{\rank_2}{\buffId_1}{\commId}{\streamId_1})
  &=
  (\ncclSendRecvOp{\rank_1}{\rank_2}{\buffId_1}{\buffId_2}{\gid\streamIds}, \commId)\\
  \mkSendRecv(\dontcare,\dontcare) &= \text{undefined}
\end{align*}
\paragraph{\(\mkCollective : \mathcal{P}(\Ranks) \times \mathcal{P}(\CCmds) \rightharpoonup \COps \times \CommIds\):} is a partial function that, given a set of ranks and a matching set of collective commands for each rank,
returns the corresponding collective operation, as well as the identifier of the communicator targeted by the operations.
For any set which does not comprise matching collective commands,
it is undefined.

In the following,  \(\gid\streamIds \defeq \set{(\rank,\streamId_\rank)\st\rank\in\ranks}\):

\begin{align*}
  &\mkCollective \big(\ranks, \{ \ncclAllReduce{\rank}{\buffId_{1,\rank}}{\buffId_{2,\rank}}{\commId}{\streamId_\rank}{\reduceOp} \mid \rank \in \ranks \} \big) \\
  &\quad\qquad\qquad = \big( \ncclAllReduceOp{\{ (\rank, \buffId_{1,\rank}) \mid \rank \in \ranks \}}{\{ (\rank, \buffId_{2,\rank}) \mid \rank \in \ranks \}}{\gid\streamIds}{\reduceOp} , \commId \big) \\[0.5em]
  &\mkCollective \big(\ranks, \{ \ncclAllGather{\rank}{\buffId_{1,\rank}}{\buffId_{2,\rank}}{\commId}{\streamId_\rank} \mid \rank \in \ranks \} \big) \\
  &\quad\qquad\qquad = \big( \ncclAllGatherOp{\{ (\rank, \buffId_{1,\rank}) \mid \rank \in \ranks \}}{\{ (\rank, \buffId_{2,\rank}) \mid \rank \in \ranks \}}{\gid\streamIds} , \commId \big) \\[0.5em]
  &\mkCollective \big(\ranks, \{ \ncclAllToAll{\rank}{\buffId_{1,\rank}}{\buffId_{2,\rank}}{\commId}{\streamId_\rank} \mid \rank \in \ranks \} \big) \\
  &\quad\qquad\qquad = \big( \ncclAllToAllOp{\{ (\rank, \buffId_{1,\rank}) \mid \rank \in \ranks \}}{\{ (\rank, \buffId_{2,\rank}) \mid \rank \in \ranks \}}{\gid\streamIds} , \commId \big) \\[0.5em]
  &\mkCollective \big(\ranks, \{ \ncclReduceScatter{\rank}{\buffId_{1,\rank}}{\buffId_{2,\rank}}{\commId}{\streamId_\rank}{\reduceOp} \mid \rank \in \ranks \} \big) \\
  &\quad\qquad\qquad = \big( \ncclReduceScatterOp{\{ (\rank, \buffId_{1,\rank}) \mid \rank \in \ranks \}}{\{ (\rank, \buffId_{2,\rank}) \mid \rank \in \ranks \}}{\gid\streamIds}{\reduceOp} , \commId \big) \\[0.5em]
  & \begin{aligned}
      \mkCollective \big(\ranks, \{ & \ncclBroadcastRoot{\rank^0}{\buffId_{\text{src}}}{\buffId_{\text{dst}, \rank^0}}{\commId}{\streamId_{\rank^0}} \}\\
      & \cup \{ \ncclBroadcastPeer{\rank}{\rank^0}{\buffId_{\text{dst}, \rank}}{\commId}{\streamId_\rank} \mid \rank \in \ranks \setminus \{ \rank^0 \} \} \big)
    \end{aligned}\\
  &\quad\qquad\qquad = \big( \ncclBroadcastOp{(\rank^0, \buffId_{\text{src}})}{\{ (\rank, \buffId_{\text{dst}, \rank}) \mid \rank \in \ranks \}}{\gid\streamIds} , \commId \big) \quad \text{if } \rank^0 \in \ranks
  \\[0.5em]
  & \begin{aligned}
    \mkCollective \big(\ranks, \{ & \ncclScatterRoot{\rank^0}{\buffId_{\text{src}}}{\buffId_{\text{dst}, \rank^0}}{\commId}{\streamId_{\rank^0}} \}\\
    & \cup \{ \ncclScatterPeer{\rank}{\rank^0}{\buffId_{\text{dst}, \rank}}{\commId}{\streamId_\rank} \mid \rank \in \ranks \setminus \{ \rank^0 \} \} \big)
    \end{aligned}\\
  &\quad\qquad\qquad = \big( \ncclScatterOp{(\rank^0, \buffId_{\text{src}})}{\{ (\rank, \buffId_{\text{dst}, \rank}) \mid \rank \in \ranks \}}{\gid\streamIds} , \commId \big) \quad \text{if } \rank^0 \in \ranks \\[0.5em]
  & \begin{aligned}
    \mkCollective \big(\ranks, \{ & \ncclGatherRoot{\rank^0}{\buffId_{\text{src}, \rank^0}}{\buffId_{\text{dst}}}{\commId}{\streamId_{\rank^0}} \}\\
    & \cup \{ \ncclGatherPeer{\rank}{\rank^0}{\buffId_{\text{src}, \rank}}{\commId}{\streamId_\rank} \mid \rank \in \ranks \setminus \{ \rank^0 \} \} \big)
    \end{aligned}\\
  &\quad\qquad\qquad = \big( \ncclGatherOp{\{ (\rank, \buffId_{\text{src}, \rank}) \mid \rank \in \ranks \}}{(\rank^0, \buffId_{\text{dst}})}{\gid\streamIds} , \commId \big) \quad \text{if } \rank^0 \in \ranks \\[0.5em]
  & \begin{aligned}
    \mkCollective \big(\ranks, \{ & \ncclReduceRoot{\rank^0}{\buffId_{\text{src}, \rank^0}}{\buffId_{\text{dst}}}{\commId}{\streamId_{\rank^0}}{\reduceOp} \}\\
    & \cup \{ \ncclReducePeer{\rank}{\rank^0}{\buffId_{\text{src}, \rank}}{\commId}{\streamId_\rank}{\reduceOp} \mid \rank \in \ranks \setminus \{ \rank^0 \} \} \big) \\
    \end{aligned}\\
  &\quad\qquad\qquad = \big( \ncclReduceOp{\{ (\rank, \buffId_{\text{src}, \rank}) \mid \rank \in \ranks \}}{(\rank^0, \buffId_{\text{dst}})}{\gid\streamIds}{\reduceOp} , \commId \big) \quad \text{if } \rank^0 \in \ranks
\end{align*}
\paragraph{\(\commit : \Ops\times\Mems\rightarrow\Mems\):}
Given an operation and a memory, returns a new memory updated according to the semantics of the operation.
\begin{align*}
 \commit(\op,\mem)={}&
 \set{\gid\buffId\mapsto\evalOp(\op,\gid\buffId,\mem)\st\gid\buffId\in\getBuffsDst{\op}}\\
 &\cup\set{\gid\buffId\mapsto\mem(\gid\buffId)\st\gid\buffId\not\in\getBuffsDst{\op}}.
\end{align*}
\paragraph{\(\evalOp : \Ops \times \BuffIds \times \Mems \rightarrow \Buffs\):}
Determines the contents of a single output buffer of a given operation.
We use \(\gid\buffIds.\ranks \defeq \set{\rank \st (\rank, \buffId) \in \gid\buffIds}\).

\begin{align*}
  &\mathsf{evalOp}(\ncclSendRecvOp{\rank_1}{\rank_2}{\buffId_1}{\buffId_2}{\gid\streamIds}, \gid\buffId, \mem)
  = \mem((\rank_1, \buffId_1)) \\[0.5em]
  &\mathsf{evalOp}(\ncclBroadcastOp{\gid\buffId_{\text{src}}}{\gid\buffIds_{\text{dst}}}{\gid\streamIds}, \gid\buffId, \mem)
  = \mem(\gid\buffId_{\text{src}}) \\[0.5em]
  &\mathsf{evalOp}(\ncclReduceOp{\gid\buffIds_{\text{src}}}{\gid\buffId_{\text{dst}}}{\gid\streamIds}{\reduceOp}, \gid\buffId, \mem)
  = \applyReduce(\reduceOp, \mset{\mem(\gid\buffId_{\text{src}}) \st \gid\buffId_{\text{src}} \in \gid\buffIds_{\text{src}}}) \\[0.5em]
  &\mathsf{evalOp}(\ncclAllReduceOp{\gid\buffIds_{\text{src}}}{\gid\buffIds_{\text{dst}}}{\gid\streamIds}{\reduceOp}, \gid\buffId, \mem)
  = \applyReduce(\reduceOp, \mset{\mem(\gid\buffId_{\text{src}}) \st \gid\buffId_{\text{src}} \in \gid\buffIds_{\text{src}}}) \\[0.5em]
  &\mathsf{evalOp}(\ncclScatterOp{\gid\buffId_{\text{src}}}{\gid\buffIds_{\text{dst}}}{\gid\streamIds}, (\rank, \buffId), \mem)
    = \mathsf{slice}(\mem(\gid\buffId_{\text{src}}), \rank, \ranks)\\
  &\qquad \text{where } \ranks = \set{\rank \st (\rank, \buffId)\in\gid\buffIds_{\text{dst}}} \\[0.5em]
  &\mathsf{evalOp}(\ncclGatherOp{\gid\buffIds_{\text{src}}}{\gid\buffId_{\text{dst}}}{\gid\streamIds}, \gid\buffId, \mem)
  = \mathsf{concat}(\{ (\rank, \mem((\rank, \buffId))) \mid (\rank, \buffId) \in \gid\buffIds_{\text{src}} \}) \\[0.5em]
  &\mathsf{evalOp}(\ncclAllGatherOp{\gid\buffIds_{\text{src}}}{\gid\buffIds_{\text{dst}}}{\gid\streamIds}, \gid\buffId, \mem)
  = \mathsf{concat}(\{ (\rank, \mem((\rank, \buffId))) \mid (\rank, \buffId) \in \gid\buffIds_{\text{src}} \}) \\[0.5em]
  &\mathsf{evalOp}(\ncclReduceScatterOp{\gid\buffIds_{\text{src}}}{\gid\buffIds_{\text{dst}}}{\gid\streamIds}{\reduceOp}, (\rank, \buffId), \mem) \\
  &\quad= \mathsf{slice}(\applyReduce(\reduceOp, \mset{\mem(\gid\buffId) \st \gid\buffId \in \gid\buffIds_{\text{src}}}), \rank, \ranks) \\
  &\qquad \text{where } \ranks = \set{\rank \st (\rank, \buffId)\in\gid\buffIds_{\text{dst}}} \\[0.5em]
  &\mathsf{evalOp}(\ncclAllToAllOp{\gid\buffIds_{\text{src}}}{\gid\buffIds_{\text{dst}}}{\gid\streamIds}, (\rank, \buffId), \mem) \\
  &\quad= \mathsf{concat}(\{ (\rank_{\text{src}}, \mathsf{slice}(\mem((\rank_{\text{src}}, \buffId_{\text{src}})), \rank, \ranks)) \mid (\rank_{\text{src}}, \buffId_{\text{src}}) \in \gid\buffIds_{\text{src}} \})\\
  &\qquad \text{where } \ranks = \set{\rank \st (\rank, \buffId)\in\gid\buffIds_{\text{dst}}}
\end{align*}
\paragraph{Eval Helpers}
We write \(\sizeof{\buff}\) for the number of elements in buffer \(\buff\).
We write \(\buff(n)\) for the \(n^{\text{th}}\) element of \(\buff\),
where \(0 \leq n < \sizeof{\buff}\).
Define \(\buffs\in\mathcal{M}(\Buffs)\) and \(\buffs(n) = \mset{\buff(n) \st \buff\in\buffs}\).
In the following definitions, \(L\in\mathbb{N}\).
All the helpers are defined partially as per the ``if'' condition given for each.
Naturally \(\evalOp\) is only defined when all calls to helper functions are defined.
\begin{align*}
  \idx &: \Ranks \times \mathcal{P}(\Ranks) \rightharpoonup \mathbb{N} \\
  \idx(\rank, \ranks) &= \sizeof{\set{\rank' \st \rank' \in \ranks, \rank' < \rank}}
  \quad \text{if } \rank \in \ranks\\[1em]
  \applyReduce &: (\mathcal{M}(\Vals) \rightarrow \Vals) \times \mathcal{M}(\Buffs) \rightharpoonup \Buffs \\
  \applyReduce(\reduceOp, \buffs) &= \buff' \\
  &\quad \text{where } \sizeof{\buff'}=L
    \text{ and } \forall k < L.\, \buff'(k)=\reduceOp(\buffs(k))\\
  &\quad \text{if } \buffs\ne\mset{}
    \text{ and } \forall\buff\in\buffs.\,\sizeof{\buff}=L\\[1em]
  \slice &: \Buffs \times \Ranks \times \mathcal{P}(\Ranks) \rightharpoonup \Buffs \\
  \slice(\buff, \rank, \ranks) &= \buff'\\
  &\quad \text{where } \sizeof{\buff'}=L
    \text{ and } \forall k < L.\, \buff'(k)=\buff(\idx(\rank,\ranks)\cdot L+k)\\
  &\quad \text{if } \rank\in\ranks \text{ and } \sizeof{\buff}=L\cdot\sizeof{\ranks}\\[1em]
  \concat &: \mathcal{P}(\Ranks \times \Buffs) \rightharpoonup \Buffs \\
  \concat(\gid\buffs) &= \buff'\\
  &\quad \text{where } \ranks=\set{\rank \st (\rank,\buff)\in\gid\buffs},\quad
    \sizeof{\buff'}=L\cdot\sizeof{\ranks}\\
  &\qquad \forall(\rank,\buff)\in\gid\buffs,\ \forall k<L.\,
    \buff'(\idx(\rank,\ranks)\cdot L+k)=\buff(k)\\
  &\quad \text{if } \gid\buffs\ne\emptyset
    \text{ and } \forall(\rank,\buff)\in\gid\buffs.\,\sizeof{\buff}=L
\end{align*}
\paragraph{\(\idx\):} given a rank and a set of ranks (including that rank),
returns the local index for that rank within the set,
which is simply equal to the number of ranks in the set less than it.
\paragraph{\(\applyReduce\):} given a reduction function and a nonempty multiset of (equally sized) buffers,
constructs a new buffer of the same length,
where the \(k^{\text{th}}\) element is obtained by reducing all the \(k^{\text{th}}\) elements of the provided buffers.
\paragraph{\(\slice\):} given a buffer and set of ranks with a nominated rank from that set,
returns a buffer segment determined by the index of the rank within the set.
In practice the set of ranks will always be given by a communicator.
\paragraph{\(\concat\):} given a nonempty set of equally sized buffer segments paired with distinct ranks,
assembles a buffer by concatenating the segments in the order given by the index of their rank.
\subsection{Alternative (Weaker) Transition Helpers}
\label{subapp:weak_transition_helpers}
We introduce the following alternative (weaker) definitions and rules, distinguished from their stronger counterparts by the subscript \(\simpleSub\):
\begin{align*}
  &\getChannelSimple{\pcmd} \defeq (\getRankSrc{\pcmd}, \getRankDst{\pcmd}, \getType{\pcmd}, \getStream{\pcmd})\\[0.5em]
  &\enqueueGroupSimple(\thread,\cmd,\streams)=\streams_1\cup\streams_2\\
  &\qquad\text{where }
    \begin{aligned}[t]
      \eventId &\text{ is fresh}\\
      \streamIds &= \set{(\getRank{\bcmd},\getStream{\bcmd})\st \bcmd\in\elemsubs{\cmd}\cap\BCmds}\\
      \streams_1 &= \textstyle\bigcup_{\streamId\in\streamIds} [\streamId\mapsto
        (\eventId,\thread,\groupToStream(\cmd,\streamId))\cdot\streams(\streamId)]\\
      \streams_2 &= \textstyle\bigcup_{\streamId\not\in\streamIds}[\streamId\mapsto\streams(\streamId)]
    \end{aligned}\\[0.5em]
  &\simple\Comms \defeq \mathcal{P}(\Ranks) \times \close{(\PCmds \times \EventIds)} \times \close{(\CCmds\times\EventIds)} \times \mathcal{M}(\Ops\times\mathcal{P}(\EventIds))
\end{align*}

\end{document}